\documentclass[aps,pra,twocolumn,amsmath,amssymb,floatfix]{revtex4-2}
\usepackage{graphicx}
\usepackage{bm}
\usepackage{booktabs}
\usepackage{amsthm}
\usepackage{xr-hyper}
\usepackage[colorlinks=true,linkcolor=blue,citecolor=blue,urlcolor=blue]{hyperref}
\newtheorem{proposition}{Proposition}

\begin{document}

\title{Electronically tunable magic drive for trapped-ion clocks using two-tone Paul traps}

\author{Varun Saxena}
\email{varunsaxena@fot.du.ac.in}
\affiliation{Department of Electronics and Communication Engineering, Faculty of Technology, University of Delhi, Delhi 110007, India}

\begin{abstract}
In trapped-ion clocks with a negative differential scalar polarizability $\Delta\alpha_0$, the time-dilation and Stark shifts from excess micromotion cancel at a ``magic'' drive frequency $\Omega_m$. That frequency is fixed by the trap's resonator, so reaching, tracking or scanning it beyond the resonator bandwidth requires rebuilding or mechanically retuning hardware. We show that a Paul trap driven by two commensurate rf tones from one quartz reference acts, to lowest order, like a single-tone trap at an effective frequency $\Omega_{\rm eff}^2=\sum_iw_i\Omega_i^2$, where $w_i$ is each tone's share of the radial stiffness. The magic condition is thereby set by an amplitude ratio and can be measured from four frequencies. Building on a waveform-independent form of the motional shift, $-(\langle v^2\rangle-\langle a^2\rangle/\Omega_m^2)/2c^2$, exact calculations confirm the theory for $^{88}$Sr$^+$ and $^{40}$Ca$^+$, with suppression factors of 141 and 215 when the ratio is set by the lowest-order formula. For a tone ratio $N_1{:}N_2$, phase-dependent errors cannot appear below relative order $q^{N_1+N_2-2}$, so 2:1 must be avoided. To first order in the micromotion amplitude, the scalar shift cancels at every ion position and for any electrode geometry when the two tones produce proportional field patterns. The main applications are ions whose magic frequency is not yet known to within a resonator bandwidth, illustrated by a design for $^{226}$Ra$^+$, and an electronic measurement of $\Delta\alpha_0$, and hence of the blackbody-shift coefficient. A simulated two-day amplitude-ratio campaign, including clock noise, calibration and cross-talk, determines $\Delta\alpha_0$ to $3\times10^{-4}$. Under identical conditions this equals the statistical precision of a frequency sweep; it needs no tunable resonator and depends on different calibrations, so the two methods are complementary. We give the requirements and costs of the drive electronics and identify when a single tone remains the better choice.
\end{abstract}

\maketitle

\section{Introduction}
\label{sec:intro}
Optical clocks based on single trapped ions and on small Coulomb crystals now report systematic uncertainties below $10^{-18}$~\cite{Ludlow2015,Brewer2019,Lindvall2025PRApplied,Multiion2026}. The radio-frequency (rf) Paul trap~\cite{Paul1990} that confines the ion also perturbs it: a residual static field pushes the ion off the rf null and produces \emph{excess micromotion} (EMM) at the drive frequency $\Omega$, which causes a second-order Doppler (time-dilation) shift and a quadratic Stark shift~\cite{Berkeland1998,Wineland1998,Keller2015}. For clock transitions with a negative differential static scalar polarizability $\Delta\alpha_0$, as in $^{40}$Ca$^+$, $^{88}$Sr$^+$, Ba$^+$ and Ra$^+$, the two shifts cancel at the magic drive frequency~\cite{Madej2012,Dube2014,Arnold2015}
\begin{equation}
\Omega_m=\frac{Q}{mc}\sqrt{-\frac{h\nu_0}{\Delta\alpha_0}},
\label{eq:Om}
\end{equation}
where $Q$ and $m$ are the ion's charge and mass and $\nu_0$ is the clock frequency. Locating $\Omega_m$ also measures $\Delta\alpha_0$, and hence the blackbody-radiation shift coefficient~\cite{Dube2014,Lindvall2025PRL}.

The magic frequency is set by hardware. The trap is driven through a high-$Q$ helical resonator~\cite{Siverns2012} whose frequency is fixed by its geometry and the trap capacitance. A single tone can be driven slightly off resonance, but the source power needed for the same trap voltage grows as $1+(2Q\delta)^2$ with the fractional detuning $\delta$, so this is practical only within one or two resonator bandwidths (Sec.~\ref{sec:compare}). Beyond that, the resonator must be rebuilt or retuned mechanically: Lindvall \emph{et al.} used a micrometer screw to tune their resonator over 14.22--14.61~MHz to locate $\Omega_m$ for $^{88}$Sr$^+$~\cite{Lindvall2025PRL}, and a helical resonator tuned by a variable capacitor in parallel with the trap covers about 12--29~MHz with $Q>300$~\cite{Guo2022}. Such tuning works, but each setting changes the load and impedance match of the resonator, so the trap voltage and the rf phases at the electrodes must be re-established at every step, and the tuning cannot be servoed electronically during clock operation; and operating clocks often run near rather than at $\Omega_m$; a recent multi-ion $^{88}$Sr$^+$ clock drives at 14.242~MHz and obtains a suppression factor of about 53~\cite{Multiion2026}. The constraint is most severe when $\Delta\alpha_0$ is known only from theory. For the $^{226}$Ra$^+$ clock, $\Delta\alpha_0=-22.2(1.7)$~a.u. is a calculated value~\cite{Sahoo2009}, so the predicted $\Omega_m/2\pi\approx6.2$~MHz is uncertain by $\pm3.8\%$, and the first Ra$^+$ clock ran at 993~kHz, far from it~\cite{Holliman2022}. A resonator with $Q=100$--300 has a fractional bandwidth of 0.3--1\%, so the uncertainty spans 4--11 bandwidths on each side.

This paper shows that a second rf tone removes this constraint. Paul traps with two rf frequencies have been developed for co-trapping species of very different charge-to-mass ratio~\cite{Trypogeorgos2016,Foot2018,Leefer2017,Bykov2024,Mikhailovskii2025}, and their single-particle and collective dynamics, multipole field imperfections and nonlinear resonances have been analyzed theoretically~\cite{Saxena2018TPS,Kansal2024Multi}. Excess micromotion in a dual-frequency trap, from stray fields and from a potential mismatch between electrodes, has been analyzed for its effect on the particles' trajectories and energy~\cite{Kansal2023EMM}; its effect on a clock transition, and hence a magic condition, has not. Driving both rod pairs of a linear trap in antiphase at a single frequency (two-phase drive) reduces axial micromotion from rf pickup on the endcaps~\cite{TwoPhase2026}; it uses one frequency and does not change the micromotion spectrum. A different route to motion-insensitive clocks, which engineers the interrogation rather than the trap, was reported recently~\cite{Lide2026}. Table~\ref{tab:prior} summarizes how these works differ in drive, purpose and control parameter. To our knowledge, the effect of a second rf tone on clock systematic shifts, and its use to set the magic condition, has not been analyzed. We do not claim two-frequency or multi-tone driving of a Paul trap as new. The contribution is a clock-focused method built on it, with the following specific results.

\begin{table*}[tbp]
\caption{Multi-frequency and phase-controlled rf drives and related clock work, compared with this paper.}
\label{tab:prior}
\begin{ruledtabular}
\begin{tabular}{p{0.30\textwidth}p{0.24\textwidth}p{0.33\textwidth}p{0.07\textwidth}}
Work & Drive & Purpose; control parameter & Clock shift\\
\hline
Two-frequency co-trapping~\cite{Trypogeorgos2016,Foot2018,Leefer2017,Bykov2024,Mikhailovskii2025} & two widely separated frequencies & confine species of very different $Q/m$; one tone per species & no\\
Dual-frequency trap theory~\cite{Saxena2018TPS,Kansal2024Multi,Kansal2023EMM} & two frequencies & trajectories, distributions, multipole fields, stray-field micromotion & no\\
Two-phase drive~\cite{TwoPhase2026} & one frequency, both pairs in antiphase & reduce axial micromotion; electrode wiring & no\\
Single-tone magic drive~\cite{Berkeland1998,Dube2014,Lindvall2025PRL} & one frequency at $\Omega_m$ & cancel micromotion shifts; $\Delta\alpha_0$ by frequency sweep & yes\\
Engineered interrogation~\cite{Lide2026} & conventional & motion-insensitive clock operation & yes\\
This work & two commensurate tones, $\Omega_2<\Omega_m<\Omega_1$ & magic condition set by $V_2/V_1$; $\Delta\alpha_0$ by amplitude scan & yes\\
\end{tabular}
\end{ruledtabular}
\end{table*}

\begin{enumerate}
\item \emph{Electronic tuning of the magic condition} (Sec.~\ref{sec:lowest}). To lowest order a two-tone trap behaves like a single-tone trap at $\Omega_{\rm eff}^2=\sum_iw_i\Omega_i^2$. The averaging argument is elementary; what matters is that $\Omega_{\rm eff}$ is set by the amplitude ratio $V_2/V_1$ over the whole range between the tones, and that it can be measured from two drive and two secular frequencies [Eq.~(\ref{eq:Oeffsec})].
\item \emph{An electronic measurement of $\Delta\alpha_0$} (Sec.~\ref{sec:dalpha}). A Monte Carlo simulation of an amplitude-ratio campaign gives $3.2\times10^{-4}$ in two days. A frequency sweep simulated under identical conditions gives the same statistical precision; the amplitude-ratio scan reaches it without a tunable resonator, over a range wide enough to locate an unknown $\Omega_m$, and with different dominant calibrations, so the two methods can check each other. For $^{226}$Ra$^+$, whose magic frequency is known only from theory, an illustrative design with tones at 10 and 4~MHz covers the whole predicted range (Sec.~\ref{sec:ra}).
\item \emph{A commensurability rule} (Sec.~\ref{sec:exact}). A closed form for the phase-dependent bias at a 2:1 ratio [Eq.~(\ref{eq:closed})] and the rule that, for a ratio $N_1{:}N_2$, such errors cannot appear below relative order $q^{N_1+N_2-2}$ (Proposition~\ref{prop:comm}); the numerics confirm that this order is attained for 2:1, 3:1 and 5:2.
\item \emph{A wiring condition for geometry-independent cancellation} (Sec.~\ref{sec:geom}). To first order in the micromotion amplitude, the scalar shift cancels for any electrode shape, stray field and ion position if, and in general only if, the two tones produce proportional field patterns (Proposition~\ref{prop:geom}). A boundary-element trap model and three-dimensional trajectories confirm this; what remains for such wirings is the wiring-independent $\mathcal O(q^2)$ residual.
\item \emph{Requirements and costs} (Sec.~\ref{sec:practical}). Tolerances on amplitude ratio, rf phases and the rf nulls of the two tones, and the costs in heating, rf dissipation, blackbody shift and rf magnetic field, together with a dual-resonant feed network.
\end{enumerate}
We do not claim as new the relation $\mathbf E=m\mathbf a/Q$, which has been used for specific cases~\cite{Chou2010,Kazakov2017}; we state it in general form (Proposition~\ref{prop:kin}) because the analysis rests on it. Where a resonator at $\Omega_m$ exists, a single tone remains the simpler and in some respects better choice (Sec.~\ref{sec:compare}). Table~\ref{tab:rules} summarizes the design rules. Supporting analyses, additional figures and numerical details are in the Supplemental Material.

\begin{table}[tbp]
\caption{Design rules for a two-tone magic drive ($^{88}$Sr$^+$, 20 + 8~MHz, radial secular frequency $\omega/2\pi=1$~MHz).}
\label{tab:rules}
\begin{ruledtabular}
\begin{tabular}{p{0.68\columnwidth}p{0.24\columnwidth}}
Rule & Basis\\
\hline
Choose $\Omega_2<\Omega_m<\Omega_1$ and set $V_2/V_1$ from Eq.~(\ref{eq:ratio}); verify $\Omega_{\rm eff}=\Omega_m$ from secular frequencies, Eq.~(\ref{eq:Oeffsec}). & Sec.~\ref{sec:lowest}\\
Use a ratio with $N_1+N_2\ge5$ (e.g.\ 5:2) and well-separated tones; for 2:1, fix $\varphi=\pi/4$. & Prop.~\ref{prop:comm}\\
Drive both tones on the same electrodes, or both balanced. & Prop.~\ref{prop:geom}\\
Derive both tones from one quartz reference; hold $V_2/V_1$ to $10^{-3}$. & Eqs.~(\ref{eq:sr}), (\ref{eq:sy})\\
Match rf phases to ${\lesssim}170~\mu$rad per tone and bring the two rf nulls within 8~nm (150~nm for a weak trim tone). & Table~\ref{tab:practical}\\
Measure $\Delta\alpha_0$ by an amplitude-ratio scan at large $E_s$, inverted with the exact model, Eq.~(\ref{eq:Ominv}); calibrate cross-talk to $10^{-5}$ above ${\sim}500$~V/m. & Sec.~\ref{sec:dalpha}\\
Within ${\sim}1.5$ resonator bandwidths of $\Omega_m$, detuning a single tone is simpler. & Sec.~\ref{sec:compare}\\
\end{tabular}
\end{ruledtabular}
\end{table}

\section{Kinematic form of the motional shift}
\label{sec:identity}

\subsection{Assumptions}
For an ion with velocity $\mathbf v$ in an electric field $\mathbf E$, the fractional shift of the clock transition is, to leading order,
\begin{equation}
\frac{\Delta\nu}{\nu_0}=-\frac{\langle v^2\rangle}{2c^2}-\frac{\Delta\alpha_0\langle E^2\rangle}{2h\nu_0}-\frac{\Delta\alpha_2\,\mathcal A}{4h\nu_0}\big\langle 3E_\parallel^2-E^2\big\rangle,
\label{eq:shift}
\end{equation}
where $\langle\cdot\rangle$ denotes a time (or ensemble) average over the interrogation~\cite{Berkeland1998,Ludlow2015,MartinezLahuerta2022}, $\Delta\alpha_{0,2}$ are the differential scalar and tensor polarizabilities, $E_\parallel$ is the field component along the quantization axis, and $\mathcal A$ is the angular factor of the probed Zeeman components. The tensor term is removed in practice by averaging over Zeeman components and is not considered further. Higher orders in $v/c$ are smaller by $(v/c)^2\sim10^{-16}$, and hyperpolarizability terms are negligible for trap fields of order $10^2$--$10^3$~V/m. The polarizability is evaluated at the frequencies of the motion (MHz), where it equals the static value to relative accuracy $(\Omega/\omega_{\rm opt})^2\sim10^{-17}$.

\subsection{The kinematic form}
Suppose that the only non-negligible force on the ion is electric. Radiation pressure is absent during dark interrogation. Gravity corresponds to a field $mg/Q\approx9\times10^{-6}$~V/m for $^{88}$Sr$^+$, and the Lorentz force from the quantization field is $\lesssim QvB\sim10^{-23}$~N. Then Newton's law $m\mathbf a=Q\mathbf E(\mathbf r,t)$ holds at every instant, and the field \emph{at the ion} is $\mathbf E=m\mathbf a/Q$. Substituting into the scalar part of Eq.~(\ref{eq:shift}) and using Eq.~(\ref{eq:Om}) gives the following result.

\begin{proposition}[kinematic form]
\label{prop:kin}
For an ion acted on only by electric forces, the scalar motional shift is
\begin{equation}
\frac{\Delta\nu}{\nu_0}=-\frac{1}{2c^2}\left(\langle v^2\rangle-\frac{\langle a^2\rangle}{\Omega_m^2}\right),\qquad
\Omega_m^2\equiv-\frac{Q^2h\nu_0}{m^2c^2\Delta\alpha_0},
\label{eq:identity}
\end{equation}
for any trajectory, drive waveform, number of tones and stray field.
\end{proposition}

\begin{proof}
With $\mathbf E=m\mathbf a/Q$ at every instant, $\langle E^2\rangle=(m/Q)^2\langle a^2\rangle$. Inserting this into the first two terms of Eq.~(\ref{eq:shift}) gives $-\langle v^2\rangle/2c^2-\Delta\alpha_0m^2\langle a^2\rangle/(2h\nu_0Q^2)$, and the definition of $\Omega_m^2$ turns the second term into $+\langle a^2\rangle/(2c^2\Omega_m^2)$.
\end{proof}

Three remarks follow. First, in the Heisenberg picture $m\ddot{\hat{\mathbf r}}=Q\mathbf E(\hat{\mathbf r},t)$ is an operator identity, so $\hat E^2=(m/Q)^2\hat a^2$ and Eq.~(\ref{eq:identity}) holds for expectation values in any motional state, including zero-point motion~\cite{MartinezLahuerta2022}. Second, for bounded stationary motion $\langle\ddot{\mathbf r}\rangle=\lim_{T\to\infty}[\dot{\mathbf r}(T)-\dot{\mathbf r}(0)]/T=0$, so $\langle\mathbf E\rangle=0$: the dc stray field is exactly balanced at the ion by the time-averaged trap field, and no separate dc Stark term arises. Third, for $\Delta\alpha_0>0$ we may define $\Omega_*^2=Q^2h\nu_0/(m^2c^2\Delta\alpha_0)$, so that
\begin{equation}
\frac{\Delta\nu}{\nu_0}=-\frac{1}{2c^2}\left(\langle v^2\rangle+\frac{\langle a^2\rangle}{\Omega_*^2}\right)\le-\frac{\langle v^2\rangle}{2c^2};
\label{eq:bound}
\end{equation}
for such ions, which include most highly charged ions~\cite{Kozlov2018}, no drive waveform can cancel the shift.

\emph{Scope.} The averages in Eq.~(\ref{eq:identity}) are over the full motion of the ion during interrogation: secular motion, intrinsic micromotion and excess micromotion together. Equation~(\ref{eq:identity}) is therefore the total second-order Doppler plus scalar Stark shift from all fields that move the ion (trap rf and dc fields, stray fields and, in a crystal, the Coulomb fields of the other ions). It does not include fields that do not move the ion appreciably, such as blackbody radiation and the probe and cooling light, whose Stark shifts are treated separately with the polarizability at their own frequencies. For a laser-cooled ion in a harmonic trap the motion is a linear superposition of a deterministic part driven by the stray field and a thermal part; their cross terms in $\langle v^2\rangle$ and $\langle a^2\rangle$ average to zero because they oscillate at different frequencies. The shift therefore separates into an excess-micromotion (EMM) part, which is the response to $E_s$ and is the subject of Secs.~\ref{sec:lowest}--\ref{sec:geom}, and a thermal part (secular motion and intrinsic micromotion), discussed in Sec.~\ref{sec:disc}. Throughout, ``EMM shift'' means the first of these, evaluated with Eq.~(\ref{eq:identity}).

The step $\mathbf E=m\mathbf a/Q$ was used by Kazakov \emph{et al.} to evaluate trap Stark shifts for a large ion crystal~\cite{Kazakov2017}, and Chou \emph{et al.} wrote the motional shift of each normal mode as time dilation multiplied by a frequency-dependent Stark correction~\cite{Chou2010}, which is the single-frequency case of Eq.~(\ref{eq:spectral}) below. Proposition~\ref{prop:kin} states the relation in general form.

\subsection{Spectral form and the generalized magic condition}
For stationary motion with one-sided velocity power spectral density $S_v(\omega)$ (summed over Cartesian components), the Wiener--Khinchin theorem gives $\langle v^2\rangle=\int_0^\infty S_v\,d\omega$ and $\langle a^2\rangle=\int_0^\infty\omega^2S_v\,d\omega$, so
\begin{equation}
\frac{\Delta\nu}{\nu_0}=-\frac{1}{2c^2}\int_0^{\infty}S_v(\omega)\left(1-\frac{\omega^2}{\Omega_m^2}\right)d\omega .
\label{eq:spectral}
\end{equation}
A motional component at frequency $\omega$ is ``Doppler-dominated'' (negative shift) when $\omega<\Omega_m$ and ``Stark-dominated'' (positive shift) when $\omega>\Omega_m$. For periodic motion $S_v=\sum_k\langle v_k^2\rangle\delta(\omega-\omega_k)$ is a sum of lines. The magic condition, generalized to any motion, is
\begin{equation}
\frac{\langle a^2\rangle}{\langle v^2\rangle}=\frac{\int\omega^2S_v\,d\omega}{\int S_v\,d\omega}=\Omega_m^2 ,
\label{eq:magicgen}
\end{equation}
that is, the velocity-weighted mean-square frequency of the motion must equal $\Omega_m^2$. For a single sinusoidal drive this reduces to $\Omega=\Omega_m$. Higher harmonics of single-tone micromotion, which spoil perfect cancellation~\cite{Leibrandt2022}, appear in Eq.~(\ref{eq:spectral}) automatically. Secular motion at $\omega\ll\Omega_m$ always contributes a negative shift; no choice of drive frequencies can cancel it.

Equation~(\ref{eq:magicgen}) suggests the central idea of this paper. If the micromotion spectrum contains components both below and above $\Omega_m$, their relative weights can be adjusted to satisfy Eq.~(\ref{eq:magicgen}). A trap driven at two frequencies $\Omega_2<\Omega_m<\Omega_1$ provides exactly this control.

\section{Two-tone trap: lowest-order theory}
\label{sec:lowest}

\subsection{Equations of motion}
\begin{figure}[tbp]
\includegraphics[width=\columnwidth]{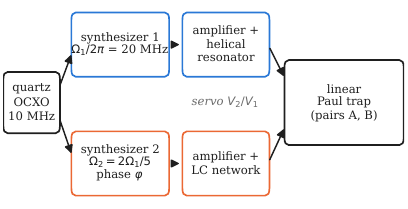}
\caption{Proposed drive architecture. Two synthesizers locked to one quartz reference generate commensurate tones (here $\Omega_2=2\Omega_1/5$) with a defined relative phase $\varphi$. The fast tone drives a conventional helical resonator. The slow tone is coupled through a separate amplifier and network, to the same or to the opposite electrode pair. The amplitude ratio $V_2/V_1$ is the only control parameter needed to reach the magic condition.}
\label{fig:block}
\end{figure}

Consider a linear Paul trap with characteristic radius $r_0$ and quadrupole efficiency $\eta$ ($\eta=1$ for hyperbolic electrodes). One diagonal pair of rods carries $V_1\cos\Omega_1t$; the second tone $V_2\cos(\Omega_2t+\varphi)$ is applied to the same pair or to the other pair (the latter is equivalent to $\varphi\to\varphi+\pi$)~\cite{Bykov2024,Foot2018}. A dc quadrupole of strength $U$ may also be present. The radial motion along $x$ under a uniform stray field $E_s$ obeys
\begin{equation}
\ddot x+\big[k_0+k_1\cos\Omega_1t+k_2\cos(\Omega_2t+\varphi)\big]x=\frac{QE_s}{m},
\label{eq:eom}
\end{equation}
with
\begin{equation}
k_i=\frac{q_i\Omega_i^2}{2},\qquad q_i=\frac{2\eta QV_i}{mr_0^2\Omega_i^2},\qquad k_0=\frac{a\Omega_1^2}{4}.
\label{eq:qdef}
\end{equation}
In $y$ the signs of $k_0$, $k_1$ and $k_2$ reverse. For a single tone, Eq.~(\ref{eq:eom}) is the Mathieu equation; with two tones it is a Hill equation~\cite{MagnusWinkler1966,McLachlan1947}. When $\Omega_1/\Omega_2=N_1/N_2$ is rational (with $N_1,N_2$ coprime), the equation is periodic with fundamental frequency $\Omega_0=\Omega_1/N_1=\Omega_2/N_2$. This happens automatically when both tones are synthesized from the same quartz reference (Fig.~\ref{fig:block}).

\subsection{Pseudopotential by averaging}
Write the field of tone $i$ as $V_i\cos(\Omega_it+\varphi_i)\,\mathbf e_i(\mathbf r)$, where $\mathbf e_i=-\nabla\phi_i$ is the field per volt of the electrode configuration driven by tone $i$. Separate the motion into slow and fast parts, $\mathbf r=\mathbf R+\bm\xi$, with $|\bm\xi|\ll|\mathbf R|$ and $\Omega_i$ much larger than the secular frequency. To first order in $\bm\xi$ (Kapitza averaging), the fast equation $m\ddot{\bm\xi}=Q\sum_iV_i\cos(\Omega_it+\varphi_i)\mathbf e_i(\mathbf R)$ gives
\begin{equation}
\bm\xi(t)=-\sum_i\frac{QV_i}{m\Omega_i^2}\,\mathbf e_i(\mathbf R)\cos(\Omega_it+\varphi_i),
\label{eq:xi}
\end{equation}
and averaging the slow equation over the fast motion yields the effective potential
\begin{equation}
U_{\rm eff}(\mathbf R)=Q\Phi_{\rm dc}(\mathbf R)+\sum_i\frac{Q^2V_i^2}{4m\Omega_i^2}\,|\mathbf e_i(\mathbf R)|^2+U_\times(\mathbf R,t).
\label{eq:Ueff}
\end{equation}
The cross term $U_\times\propto V_1V_2\,\mathbf e_1\!\cdot\!\mathbf e_2\cos[(\Omega_1-\Omega_2)t+\dots]$ oscillates at the difference frequency and averages to zero when $|\Omega_1-\Omega_2|\gg\omega$. Its residual effect is the parametric drive responsible for the combination resonances of Sec.~\ref{S-sec:stab}. For the quadrupole field $\mathbf e_i=(\eta/r_0^2)(-x,y,0)$, Eq.~(\ref{eq:Ueff}) gives the secular frequency
\begin{equation}
\omega^2=K_0+K_1+K_2,\qquad K_0=\frac{a\Omega_1^2}{4},\quad K_i=\frac{q_i^2\Omega_i^2}{8}\propto\frac{V_i^2}{\Omega_i^2}.
\label{eq:secular}
\end{equation}

\subsection{First-order micromotion and the lowest-order shift}
A stray field $E_s$ along $x$ displaces the ion by $u_0=QE_s/(m\omega^2)$. By Eq.~(\ref{eq:xi}), the trajectory to first order in $q_i$ is
\begin{equation}
x(t)\simeq u_0\Big[1+\tfrac{q_1}{2}\cos\Omega_1t+\tfrac{q_2}{2}\cos(\Omega_2t+\varphi)\Big],
\label{eq:mm}
\end{equation}
so each tone contributes its own micromotion line, with velocity amplitude $u_0q_i\Omega_i/2$ and acceleration amplitude $u_0q_i\Omega_i^2/2$. For $\Omega_1\neq\Omega_2$ the two lines are orthogonal under time averaging, and
\begin{equation}
\langle v^2\rangle=u_0^2\sum_{i=1,2}K_i,\qquad \langle a^2\rangle=u_0^2\sum_{i=1,2}K_i\Omega_i^2 .
\label{eq:va}
\end{equation}
Inserting Eq.~(\ref{eq:va}) into Eq.~(\ref{eq:identity}) gives the lowest-order EMM shift,
\begin{equation}
\frac{\Delta\nu}{\nu_0}=-\,\mathcal C\sum_{i=1,2}w_i\left(1-\frac{\Omega_i^2}{\Omega_m^2}\right),
\label{eq:LO}
\end{equation}
with
\begin{equation}
\mathcal C\equiv\frac{(QE_s/m)^2}{2c^2\omega^2},\qquad w_i\equiv\frac{K_i}{\omega^2}.
\label{eq:Cw}
\end{equation}
Here $w_i$ is the fraction of the radial stiffness supplied by tone $i$. For a single tone ($w_1=1$) Eq.~(\ref{eq:LO}) reproduces the standard result~\cite{Berkeland1998,Dube2014}. The shift scale $\mathcal C$ is the time-dilation shift of a single-tone trap far below the magic frequency. For $^{88}$Sr$^+$ at $\omega/2\pi=1$~MHz and $E_s=1$~V/m, $\mathcal C=1.70\times10^{-19}$. All shifts scale as $E_s^2$.

\subsection{Effective drive frequency and the two-tone magic condition}
Equation~(\ref{eq:LO}) vanishes when
\begin{equation}
\Omega_{\rm eff}^2\equiv\frac{w_1\Omega_1^2+w_2\Omega_2^2}{w_1+w_2}=\frac{V_1^2+V_2^2}{V_1^2/\Omega_1^2+V_2^2/\Omega_2^2}=\Omega_m^2 .
\label{eq:Oeff}
\end{equation}
This condition does not depend on $E_s$ (magnitude or direction), on $U$, or on $\varphi$. As in single-tone operation, it therefore holds simultaneously for every ion of a crystal, whatever its displacement~\cite{Arnold2015}. Because $\Omega_{\rm eff}$ varies continuously between $\Omega_2$ and $\Omega_1$ as $V_2/V_1$ is tuned, any $\Omega_m$ in that interval can be reached. Solving Eq.~(\ref{eq:Oeff}) gives the required stiffness fraction and voltage ratio,
\begin{equation}
\frac{w_2}{w_1+w_2}=\frac{\Omega_1^2-\Omega_m^2}{\Omega_1^2-\Omega_2^2},\qquad
\left(\frac{V_2}{V_1}\right)^2=\frac{1-\Omega_m^2/\Omega_1^2}{\Omega_m^2/\Omega_2^2-1}.
\label{eq:ratio}
\end{equation}
The stiffness fractions are themselves measurable frequencies. If $\omega_i$ denotes the secular frequency with tone $i$ alone, then $w_i\propto\omega_i^2$ and
\begin{equation}
\Omega_{\rm eff}^2=\frac{\omega_1^2\Omega_1^2+\omega_2^2\Omega_2^2}{\omega_1^2+\omega_2^2}.
\label{eq:Oeffsec}
\end{equation}
Equation~(\ref{eq:Oeffsec}) builds the magic condition from four frequencies: the two drive frequencies, known to the accuracy of the quartz reference, and the two secular frequencies, which can be measured by motional spectroscopy at the hertz level.

\squeezetable
\begin{table}[tbp]
\caption{Example designs (radial $\omega/2\pi=1$~MHz, $r_0=0.5$~mm, $\eta=1$, $a=0$). Shifts marked $^*$ are fractional EMM shifts for $E_s=1$~V/m and scale as $E_s^2$.}
\label{tab:design}
\begin{ruledtabular}
\begin{tabular}{lcc}
 & $^{88}$Sr$^+$ & $^{40}$Ca$^+$\\
\hline
$\Delta\alpha_0$ ($10^{-40}$ J\,m$^2$/V$^2$) & $-4.8314$~\cite{Lindvall2025PRL} & $-7.307$~\cite{Huang2022Ca}\\
$\Omega_m/2\pi$ from Eq.~(\ref{eq:Om}) (MHz) & 14.392 & 24.746\\
$\Omega_1/2\pi$, $\Omega_2/2\pi$ (MHz), 5:2 & 20, 8 & 30, 12\\
$w_2$ at magic, Eq.~(\ref{eq:ratio}) & 0.5741 & 0.3805\\
$V_2/V_1$ at magic & 0.4644 & 0.3135\\
$q_1$, $q_2$ & 0.092, 0.268 & 0.074, 0.145\\
$V_1$, $V_2$ (V) & 166, 77 & 137, 43\\
\hline
Shift, tone 1 alone$^*$ & $+1.58\times10^{-19}$ & $+3.86\times10^{-19}$\\
Shift, tone 2 alone$^*$ & $-1.17\times10^{-19}$ & $-6.28\times10^{-19}$\\
Time-dilation part at magic$^*$ & $-1.71\times10^{-19}$ & $-8.25\times10^{-19}$\\
Lowest-order residual$^*$ & $-1.21\times10^{-21}$ & $-3.83\times10^{-21}$\\
Suppression factor & 141 & 215\\
\end{tabular}
\end{ruledtabular}
\end{table}

Table~\ref{tab:design} lists two example designs. The $^{40}$Ca$^+$ value of $\Omega_m$ uses the polarizability derived from a magic-wavelength measurement~\cite{Huang2022Ca}; it differs slightly from the 24.8~MHz used in operating $^{40}$Ca$^+$ clocks~\cite{Zhang2020Ca}, which is immaterial to the method. In both cases the voltages are modest, and the slow tone runs at $q_2<0.3$, well inside the stable region (Sec.~\ref{S-sec:stab}).

\section{Exact treatment and perturbation theory}
\label{sec:exact}

\emph{Terminology.} Three quantities are kept apart in what follows. The \emph{lowest-order magic condition} is Eq.~(\ref{eq:ratio}), with stiffness share $w_2^{(0)}$. The \emph{exact magic point} $w_2^*$ is the root of the harmonic-balance shift of Eq.~(\ref{eq:eom}); it is exact within this model (a single ion, the stated fields, no damping), not for a real trap. The \emph{lowest-order residual} is the harmonic-balance shift evaluated at $w_2^{(0)}$, and the \emph{suppression factor} is the time-dilation part divided by this residual. Cancellation at $w_2^{(0)}$ is therefore a lowest-order statement, and the residual it leaves is computed, not assumed to vanish.

\subsection{Harmonic balance}
For commensurate tones the periodic steady-state solution of Eq.~(\ref{eq:eom}) can be found exactly by expanding $x(t)=\sum_{n=-M}^{M}c_ne^{in\Omega_0t}$. Substitution gives the banded linear system
\begin{multline}
\big(k_0-n^2\Omega_0^2\big)c_n+\tfrac{k_1}{2}\big(c_{n-N_1}+c_{n+N_1}\big)\\
+\tfrac{k_2}{2}\big(e^{i\varphi}c_{n-N_2}+e^{-i\varphi}c_{n+N_2}\big)=\frac{QE_s}{m}\,\delta_{n0},
\label{eq:hb}
\end{multline}
from which
\begin{equation}
\langle v^2\rangle=\sum_n n^2\Omega_0^2|c_n|^2,\qquad \langle a^2\rangle=\sum_n n^4\Omega_0^4|c_n|^2 .
\label{eq:hbmoments}
\end{equation}
Inserting these into Eq.~(\ref{eq:identity}) gives the shift to all orders in $q_i$, including all harmonics and intermodulation products $|n_1\Omega_1\pm n_2\Omega_2|$. The truncation $M=40$ already agrees with $M=120$ to better than $10^{-13}$ (Appendix~\ref{app:num}). As an independent check, we integrated Eq.~(\ref{eq:eom}) for the $^{88}$Sr$^+$ design in the time domain. The time-domain shift, $-1.2145\times10^{-21}$, agrees with harmonic balance ($-1.2146\times10^{-21}$) to $1.4\times10^{-4}$, and the mean field at the ion, $\langle E\rangle/E_s=-1.2\times10^{-10}$, vanishes as predicted in Sec.~\ref{sec:identity}.

\begin{figure}[tbp]
\includegraphics[width=\columnwidth]{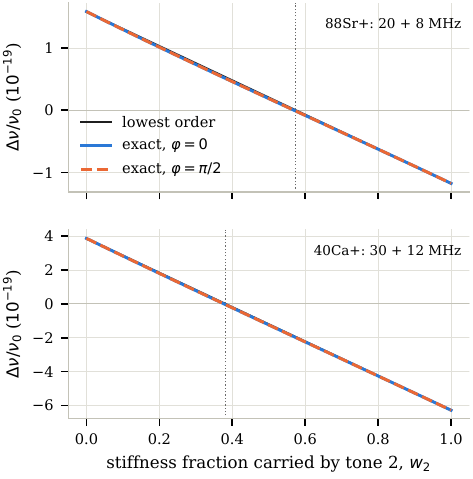}
\caption{EMM shift ($E_s=1$~V/m, $\omega/2\pi=1$~MHz) versus the stiffness fraction of the slow tone, for (a) $^{88}$Sr$^+$ (upper panel) and (b) $^{40}$Ca$^+$ (lower panel). The lowest-order theory, Eq.~(\ref{eq:LO}), and exact harmonic-balance results for $\varphi=0$ and $\pi/2$ coincide on this scale. The endpoints $w_2=0$ and $w_2=1$ are single-tone operation at $\Omega_1$ and $\Omega_2$. The dotted line marks the lowest-order magic condition, Eq.~(\ref{eq:ratio}).}
\label{fig:shift}
\end{figure}

\subsection{Accuracy of the lowest-order theory}
Figure~\ref{fig:shift} shows the shift as the slow-tone fraction $w_2$ is varied at fixed total stiffness. The shift is linear in $w_2$ and crosses zero at the point predicted by Eq.~(\ref{eq:ratio}). At this lowest-order magic condition the exact (harmonic-balance) residual is $-1.21\times10^{-21}$ for $^{88}$Sr$^+$ and $-3.83\times10^{-21}$ for $^{40}$Ca$^+$ (Table~\ref{tab:design}), suppressions of 141 and 215 relative to the time-dilation part. The residual changes by less than 2\% between $\varphi=0$ and $\pi/2$.

\begin{figure}[tbp]
\includegraphics[width=\columnwidth]{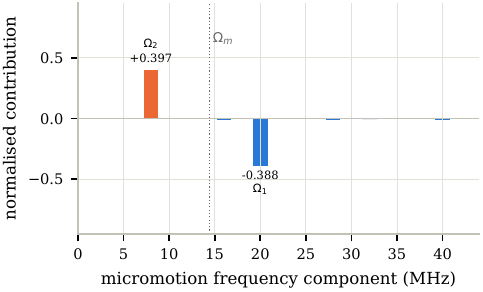}
\caption{Contribution of each micromotion frequency component to the EMM shift, $\langle v_k^2\rangle(1-\omega_k^2/\Omega_m^2)/\langle v^2\rangle$, for $^{88}$Sr$^+$ at the lowest-order magic condition (20 + 8~MHz). Components below $\Omega_m$ (orange) shift the clock negatively through time dilation; those above (blue) shift it positively through the Stark effect. Intermodulation lines (not labeled) carry less than 0.4\%.}
\label{fig:spectrum}
\end{figure}

Figure~\ref{fig:spectrum} shows where the residual comes from, using the spectral form, Eq.~(\ref{eq:spectral}). The micromotion lines at $\Omega_2$ and $\Omega_1$ contribute $+0.397$ and $-0.388$ of $\langle v^2\rangle$ and nearly cancel. The leftover comes from the intermodulation lines $\Omega_1\pm\Omega_2$ ($+0.0022$ and $-0.0036$) and from $2\Omega_1$ ($-0.0004$). These lines appear at second order in $q$, so the residual scales as $q^2\propto\omega^2$.

\subsection{Second-order perturbation theory}
\label{sec:pert}
To understand the residual and its dependence on the tone ratio, we expand $x=u_0+x^{(1)}+x^{(2)}+\dots$ in powers of $q$, setting $k_0=0$ and $\varphi_1=0$, $\varphi_2=\varphi$. At first order, $\ddot x^{(1)}=-u_0[k_1\cos\Omega_1t+k_2\cos(\Omega_2t+\varphi)]$, which reproduces Eq.~(\ref{eq:mm}),
\begin{equation}
x^{(1)}=u_0\Big[\tfrac{q_1}{2}\cos\Omega_1t+\tfrac{q_2}{2}\cos(\Omega_2t+\varphi)\Big].
\label{eq:x1}
\end{equation}
At second order, $\ddot x^{(2)}=-[k_1\cos\Omega_1t+k_2\cos(\Omega_2t+\varphi)]\,x^{(1)}$. The constant part of the right-hand side is the ponderomotive force, which is balanced by the stray field and fixes $u_0$. Using $\cos A\cos B=\tfrac12[\cos(A+B)+\cos(A-B)]$ and integrating the oscillating part twice gives
\begin{multline}
\frac{x^{(2)}}{u_0}=\frac{q_1^2}{32}\cos2\Omega_1t+\frac{q_2^2}{32}\cos(2\Omega_2t+2\varphi)\\
+\sum_\pm\frac{q_1q_2(\Omega_1^2+\Omega_2^2)}{8(\Omega_1\pm\Omega_2)^2}\cos\big[(\Omega_1\pm\Omega_2)t\pm\varphi\big].
\label{eq:x2}
\end{multline}
For a single tone this reduces to the familiar $q^2/32$ second harmonic.

\emph{Non-resonant ratios.} If no line of Eq.~(\ref{eq:x2}) coincides with a line of Eq.~(\ref{eq:x1}), all lines are distinct and $\langle v^2\rangle$, $\langle a^2\rangle$ add line by line. The second-order lines then change the shift only at relative order $q^2$. Together with the $\mathcal O(q^2)$ correction to the secular frequency (the Mathieu relation $\beta^2=q^2/2+7q^4/128+\dots$), they produce a phase-independent offset of the magic point that scales as $\omega^2$.

\begin{figure}[tbp]
\includegraphics[width=\columnwidth]{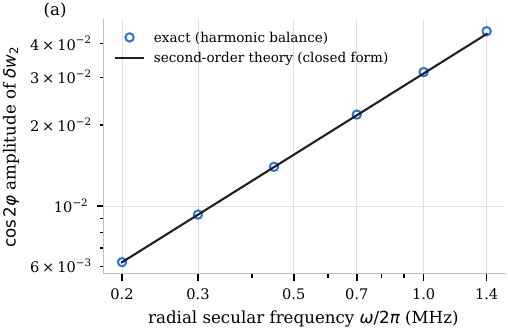}\\[2pt]
\includegraphics[width=\columnwidth]{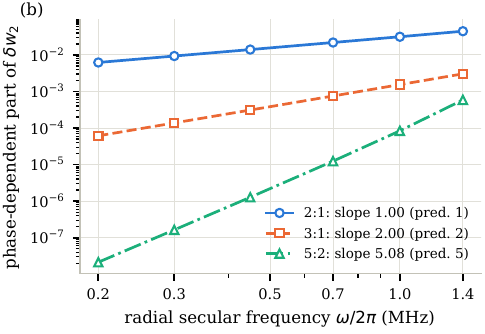}
\caption{Second-order theory. (a) Amplitude of the $\cos2\varphi$ dependence of the magic stiffness fraction for 2:1 tones ($^{88}$Sr$^+$, 20 + 10~MHz): exact harmonic balance (circles) and the closed form, Eq.~(\ref{eq:closed}) (line). (b) Phase-dependent part of the magic offset for 2:1, 3:1 and 5:2 tones versus $\omega$ ($\propto q$). The fitted slopes agree with Proposition~\ref{prop:comm}.}
\label{fig:theory}
\end{figure}

\emph{The 2:1 ratio.} For $\Omega_1=2\Omega_2$ two coincidences occur: the $2\Omega_2$ line of Eq.~(\ref{eq:x2}) falls on $\Omega_1$, and the $\Omega_1-\Omega_2$ line falls on $\Omega_2$. Adding amplitudes at equal frequencies with $|ae^{i\alpha}+be^{-i\alpha}|^2=a^2+b^2+2ab\cos2\alpha$, the phase-dependent parts of the mean-square velocities are
\begin{align}
\delta\langle v^2\rangle_{\Omega_1}&=\Omega_1^2u_0^2\,\frac{q_1}{2}\,\frac{q_2^2}{32}\cos2\varphi,\label{eq:dv1}\\
\delta\langle v^2\rangle_{\Omega_2}&=\Omega_2^2u_0^2\,\frac{q_2}{2}\,\frac{q_1q_2(\Omega_1^2+\Omega_2^2)}{8\Omega_2^2}\cos2\varphi .\label{eq:dv2}
\end{align}
Inserting these into Eq.~(\ref{eq:spectral}) and dividing by the slope $\partial(\Delta\nu/\nu_0)/\partial w_2$ [Eq.~(\ref{eq:sw}) below] gives a closed form for the phase-dependent shift of the magic point,
\begin{equation}
\delta w_2=\cos2\varphi\,\frac{q_1q_2^2\Big[\frac{\Omega_1^2}{64}\big(1-\frac{\Omega_1^2}{\Omega_m^2}\big)+\frac{\Omega_1^2+\Omega_2^2}{16}\big(1-\frac{\Omega_2^2}{\Omega_m^2}\big)\Big]}{\frac{1}{8}(q_1^2\Omega_1^2+q_2^2\Omega_2^2)\,(\Omega_1^2-\Omega_2^2)/\Omega_m^2}.
\label{eq:closed}
\end{equation}
This is of order $q$, not $q^2$. Its sign is such that $\varphi=0$ lowers the exact magic $w_2$: the extra Doppler-weighted power at $\Omega_2$ must be compensated by giving more stiffness to the Stark-dominated tone. Figure~\ref{fig:theory}(a) compares Eq.~(\ref{eq:closed}) with the exact amplitude. The agreement is 0.1\% at $\omega/2\pi=0.2$~MHz, 1.2\% at 1~MHz (0.0310 against 0.0314) and 2.3\% at 1.4~MHz.

\emph{General ratios.} The same counting extends to any ratio.
\begin{proposition}[commensurability order]
\label{prop:comm}
Let $\Omega_1{:}\Omega_2=N_1{:}N_2$ with $N_1,N_2$ coprime, $a=0$ and a uniform stray field, and let both Mathieu parameters scale with one small parameter, $q_i=r_iq$ with fixed $r_i$ and $q\ll1$ (fixed frequencies and stiffness shares, varying total confinement, so that $q\propto\omega$). Then the part of $\langle v^2\rangle$ and $\langle a^2\rangle$ that depends on the relative phase $\varphi$ is of relative order $q^{N_1+N_2-2}$ or higher, compared with the phase-independent $\mathcal O(q^2)$ mean-square velocity, and at order $q^{N_1+N_2-2}$ it varies as $\cos(N_1\varphi+\mathrm{const})$. The same bound holds for the phase-dependent part of the EMM shift at fixed $w_2$ and for the phase-dependent displacement of the exact magic point.
\end{proposition}
\begin{proof}[Argument]
A line at frequency $|a\Omega_1+b\Omega_2|$, with integers $a,b$, first appears at perturbative order $|a|+|b|$ and carries the phase $b\varphi$. Two lines at the same frequency, $(a,b)$ and $(a',b')$, satisfy $(a-a')\Omega_1=-(b-b')\Omega_2$; for coprime $N_1,N_2$ this forces $(a-a',b-b')=\pm s(N_2,-N_1)$ with integer $s\ge1$, so their relative phase is $sN_1\varphi$. By the triangle inequality the product of their amplitudes is of order $q^{|a|+|b|+|a'|+|b'|}\le q^{N_1+N_2}$ in magnitude. Relative to the leading $\mathcal O(q^2)$ mean-square velocity the interference term is therefore of order $q^{N_1+N_2-2}$ or higher, with $s=1$ giving the lowest order.
\end{proof}
The magic-point displacement inherits the order of the shift because it equals the phase-dependent shift divided by the slope $\partial(\Delta\nu/\nu_0)/\partial w_2$, which is of the same order, $q^2$, as the phase-independent shift [Eq.~(\ref{eq:sw})]. The proposition therefore identifies the first order at which phase dependence is allowed, which is also the generic order; it does not guarantee that the coefficient at that order is nonzero. Cancellations between the two interfering lines, or particular values of the frequencies relative to $\Omega_m$, can remove it, in which case the phase dependence starts at higher order. For 2:1 the coefficient is given in closed form by Eq.~(\ref{eq:closed}) and is nonzero for the designs considered here.
The minimal orders are 1, 2, 5 and 8 for 2:1, 3:1, 5:2 and 7:3. The exact numerics (Fig.~\ref{fig:theory}(b)) give fitted exponents $1.004$, $2.002$ and $5.08$ for the first three. These fits support the proposition and show that, for these ratios, the minimal order is attained; and the phase-independent part scales as $q^2$ in every case (fitted exponents $2.006$, $2.010$, $2.023$). The design rule is therefore to choose $N_1+N_2\ge5$, or, if a low-order ratio is unavoidable, to fix $\varphi$ at a zero of Eq.~(\ref{eq:closed}), namely $\varphi=\pi/4$ for 2:1.

\subsection{Phase dependence and determination of \texorpdfstring{$\Delta\alpha_0$}{Delta alpha0}}
\begin{figure}[tbp]
\includegraphics[width=\columnwidth]{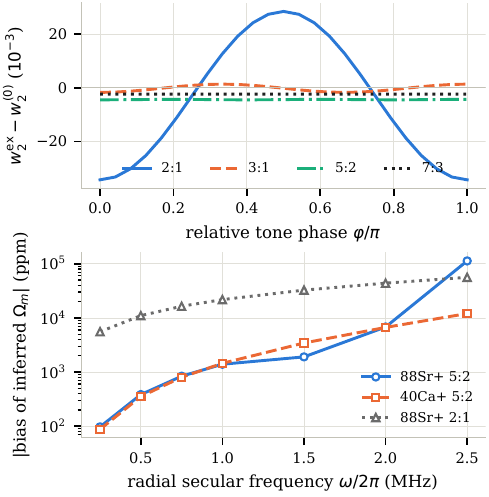}
\caption{(a) Upper panel: offset of the exact magic stiffness fraction from the lowest-order value versus tone phase, for $^{88}$Sr$^+$ at several commensurate ratios ($\omega/2\pi=1$~MHz). (b) Lower panel: bias in $\Omega_m$ inferred from Eq.~(\ref{eq:Oeffsec}) using exact single-tone secular frequencies, evaluated at the exact magic point. The bias grows as $\omega^2$ for 5:2 tones and as $\omega$ for 2:1 tones.}
\label{fig:exact}
\end{figure}

The exact magic point is found by root-finding the harmonic-balance shift in $w_2$. Figure~\ref{fig:exact}(a) shows its offset from the lowest-order value as a function of $\varphi$ for four ratios at $\omega/2\pi=1$~MHz. For 5:2 and 7:3 the offset is small ($-4.4\times10^{-3}$ and $-2.3\times10^{-3}$) and independent of $\varphi$ to within $2\times10^{-4}$. For 3:1 it oscillates between $-1.7\times10^{-3}$ and $+1.4\times10^{-3}$. For 2:1 it swings between $-3.4\times10^{-2}$ and $+2.8\times10^{-2}$, as Eq.~(\ref{eq:closed}) predicts. At 2:1 the lowest-order setting leaves a residual of $-7.1\times10^{-21}$ ($\varphi=0$) or $+8.1\times10^{-21}$ ($\varphi=\pi/2$), six to seven times worse than at 5:2.

Suppose the magic point is located experimentally by scanning $V_2/V_1$ with a deliberately large $E_s$, as in the interleaved high-EMM method~\cite{Dube2014,Lindvall2025PRL}, and $\Omega_m$ is then inferred from Eq.~(\ref{eq:Oeffsec}). Figure~\ref{fig:exact}(b) gives the systematic bias of this simple inference, computed by evaluating Eq.~(\ref{eq:Oeffsec}) with exact Mathieu secular frequencies at the exact magic point. For 5:2 tones the bias is about $1\times10^{-4}$ at $\omega/2\pi=0.25$~MHz and $1.4\times10^{-3}$ at 1~MHz, scaling as $\omega^2$. The bias in $\Delta\alpha_0$ is twice as large, since $\Delta\alpha_0\propto\Omega_m^{-2}$. Because the bias is deterministic, it can be removed by applying the harmonic-balance model to the measured $q_1$ and $q_2$; the residual uncertainty then depends on how well $q_i$ and the trap geometry are known. For 2:1 tones the bias is ${\sim}10^{-2}$ and phase-dependent, which again rules that ratio out.

\subsection{Stability}
\label{sec:stabsum}

\begin{figure}[tbp]
\includegraphics[width=\columnwidth]{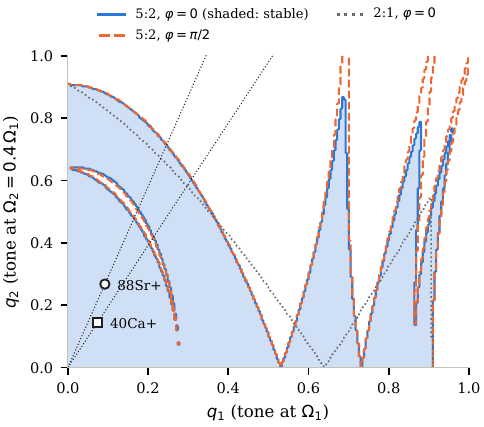}
\caption{Floquet stability diagram (stable in both $x$ and $y$, $a=0$) for 5:2 tones with $\varphi=0$ (shaded) and $\pi/2$ (dashed boundary); the 2:1 boundary (dotted) is shown for comparison. Markers show the $^{88}$Sr$^+$ and $^{40}$Ca$^+$ designs of Table~\ref{tab:design}; fine dotted lines show the magic ratio $q_2/q_1$ as the trap depth is varied.}
\label{fig:stab}
\end{figure}
Floquet analysis of Eq.~(\ref{eq:eom}) shows that for 5:2 tones the stable region in the $(q_1,q_2)$ plane extends to the single-tone Mathieu limit $q_2\approx0.91$ and to $q_1\approx0.53$, where the parametric condition $2\omega=2\Omega_0$ is first met; narrow combination-resonance tongues open at $2\omega=n\Omega_0$, as in earlier studies of two-frequency traps~\cite{Trypogeorgos2016,Foot2018,Mikhailovskii2025,Saxena2018TPS}. Both design points of Table~\ref{tab:design} lie deep inside the stable region, and quartz-referenced synthesis keeps the tone ratio exactly at its design value, so no resonance can drift into the operating point (Figs.~\ref{fig:stab} and~\ref{S-fig:tongues}).

\section{Electronic measurement of \texorpdfstring{$\Delta\alpha_0$}{Delta alpha0}}
\label{sec:dalpha}
The magic condition measures $\Delta\alpha_0$ through Eq.~(\ref{eq:Om}). With a single tone, $\Omega_m$ is located by sweeping the drive frequency, which requires a tunable resonator~\cite{Dube2014,Lindvall2025PRL}. With two tones the sweep is replaced by a scan of $V_2/V_1$ at fixed frequencies. Inferring $\Omega_m$ from the lowest-order formula, Eq.~(\ref{eq:Oeffsec}), is biased by $1.4\times10^{-3}$ at $\omega/2\pi=1$~MHz (Fig.~\ref{fig:exact}), but the bias is deterministic and can be removed exactly. To test whether this route can compete with the frequency-sweep measurement, we simulated a complete campaign. A stray field $E_s$ along $x$ is applied with the dc electrodes (high-EMM state) and interleaved with the compensated state. The differential clock shift is measured at seven values of $w_2$ spanning $\pm0.006$ around the expected zero, with the total radial frequency held at 1~MHz. A weighted straight-line fit gives the zero crossing $w_2^*$. Setting $\Delta\nu=0$ in Eq.~(\ref{eq:identity}) gives the magic frequency exactly,
\begin{equation}
\Omega_m^2=\frac{\langle a^2\rangle}{\langle v^2\rangle}\bigg|_{w_2^*},
\label{eq:Ominv}
\end{equation}
with $\langle v^2\rangle$ and $\langle a^2\rangle$ from the harmonic-balance model of the trap. Then $\delta(\Delta\alpha_0)/\Delta\alpha_0=-2\,\delta\Omega_m/\Omega_m$. The zero crossing does not depend on the magnitude of $E_s$, so its calibration does not enter.

\begin{figure}[tbp]
\includegraphics[width=0.62\columnwidth]{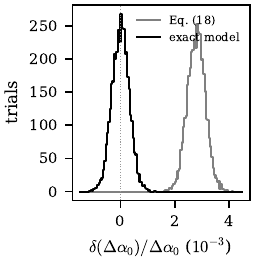}
\caption{Monte Carlo distribution of the inferred $\Delta\alpha_0$ for a two-day amplitude-ratio campaign at $E_s=300$~V/m ($^{88}$Sr$^+$, 20 + 8~MHz, 4000 trials), using the exact model, Eq.~(\ref{eq:Ominv}), or the simple formula, Eq.~(\ref{eq:Oeffsec}).}
\label{fig:mc}
\end{figure}

Each Monte Carlo trial draws the clock noise ($10^{-15}/\sqrt{\tau}$ per configuration, appropriate for a few-ion $^{88}$Sr$^+$ clock) and three systematic effects: the calibration of $w_2$ from the single-tone secular frequencies, each $\omega_i^2$ known to $10^{-5}$; amplitude cross-talk or compression when both tones are on, which changes $V_2/V_1$ by $10^{-4}$ relative to the calibration; and an offset of $2\times10^{-19}$ between the high- and low-EMM states, for example from a different secular temperature.
Table~\ref{tab:dalpha} and Fig.~\ref{fig:mc} give the results of 4000 trials per scenario. Inverting with Eq.~(\ref{eq:Ominv}) is unbiased to ${<}2\times10^{-6}$. The simple formula, Eq.~(\ref{eq:Oeffsec}) with exact single-tone secular frequencies, is biased by $+2.8\times10^{-3}$ in $\Delta\alpha_0$, as found above. At 300~V/m the campaign is limited by statistics and reaches $3.2\times10^{-4}$ in two days. At 1000~V/m (ion 28~$\mu$m off axis) the statistical part falls to $3\times10^{-5}$, and the amplitude cross-talk dominates the total of $8\times10^{-5}$.

\emph{Comparison under equal conditions.} The published frequency-sweep result, $4.1\times10^{-4}$~\cite{Lindvall2025PRL}, was obtained with a real clock and its own noise, so it cannot be compared directly with these simulated numbers. We therefore simulated a single-tone frequency sweep with the same ion, field, clock noise, state offset, number of points and total time; the rf amplitude is reset at each frequency to hold $\omega/2\pi=1$~MHz, with the same $10^{-5}$ error on $\omega^2$ (Table~\ref{tab:dalpha}, last rows). Its precision is the same as that of the amplitude-ratio scan at 300~V/m, and it does not depend on whether the sweep spans $\pm0.48\%$ (the span in $\Omega_{\rm eff}$ of the two-tone scan) or $\pm1.35\%$ (the range of Ref.~\cite{Lindvall2025PRL}), because the zero crossing is determined by the clock statistics. At 1000~V/m the sweep reaches $2.9\times10^{-5}$, whereas the amplitude-ratio scan is limited by cross-talk to $8\times10^{-5}$; calibrating the cross-talk to $10^{-5}$ brings it to $3.0\times10^{-5}$. The simulated sweep omits the frequency dependence of the resonator's voltage and phase response, which is specific to each setup and which the amplitude-ratio scan avoids by keeping both frequencies fixed.

The amplitude-ratio scan therefore does not offer higher precision than a frequency sweep. Its advantages are that it requires no tunable resonator and that the scan range is set by the choice of tones rather than by the resonator. The two methods also differ in their dominant calibrations: a frequency sweep depends on the frequency-dependent voltage and phase response of the resonator and trap, the amplitude-ratio scan on the calibration of $V_2/V_1$ (cross-talk) and of the secular frequencies. They are not fully independent, since both share the clock statistics, the offset between high- and low-EMM states, the trap model used to remove the $\mathcal O(q^2)$ residual, and the conversion from $\Omega_m$ to $\Delta\alpha_0$, Eq.~(\ref{eq:Om}). They are therefore complementary cross-checks rather than independent measurements.

\begin{table}[tbp]
\squeezetable
\caption{Simulated uncertainty of $\Delta\alpha_0$ from an amplitude-ratio campaign ($^{88}$Sr$^+$, 20 + 8~MHz, $\omega/2\pi=1$~MHz, exact-model inversion, 4000 trials), and from a single-tone frequency sweep with the same field, clock noise, state offset, points and time. Entries are relative standard deviations.}
\label{tab:dalpha}
\begin{ruledtabular}
\begin{tabular}{lccc}
 & 300~V/m, 2~d & 1000~V/m, 2~d & 300~V/m, 10~d\\
\hline
Clock statistics & $3.1\times10^{-4}$ & $2.8\times10^{-5}$ & $1.4\times10^{-4}$\\
$w_2$ calibration ($10^{-5}$) & $6\times10^{-6}$ & $6\times10^{-6}$ & $6\times10^{-6}$\\
Cross-talk ($10^{-4}$) & $7.9\times10^{-5}$ & $7.6\times10^{-5}$ & $7.6\times10^{-5}$\\
State offset ($2\times10^{-19}$) & $1.3\times10^{-5}$ & $1.2\times10^{-6}$ & $1.3\times10^{-5}$\\
Total & $3.2\times10^{-4}$ & $8.2\times10^{-5}$ & $1.6\times10^{-4}$\\
Total, cross-talk $10^{-5}$ & $3.1\times10^{-4}$ & $3.0\times10^{-5}$ & $1.4\times10^{-4}$\\
\hline
\multicolumn{4}{l}{\emph{Single-tone frequency sweep, same conditions}}\\
Span $\pm0.48\%$ & $3.2\times10^{-4}$ & $2.9\times10^{-5}$ & --\\
Span $\pm1.35\%$ & $3.2\times10^{-4}$ & $2.9\times10^{-5}$ & --\\
\end{tabular}
\end{ruledtabular}
\end{table}

\section{An illustrative design for an ion with an unknown magic frequency: \texorpdfstring{$^{226}$Ra$^+$}{Ra+}}
\label{sec:ra}
For $^{226}$Ra$^+$ the calculated $\Delta\alpha_0=-22.2(1.7)$~a.u.~\cite{Sahoo2009} places $\Omega_m/2\pi$ between 5.96 and 6.44~MHz, and the first Ra$^+$ clock ran at 993~kHz~\cite{Holliman2022}. This section illustrates how the two-tone method would be designed for such an ion; it is a design calculation, not a demonstration. Tones at 10 and 4~MHz (ratio 5:2) cover this range with a single amplitude ratio (Table~\ref{tab:ra}). We computed the exact magic share by harmonic balance for each value of $\Delta\alpha_0$. At a radial secular frequency of 0.5~MHz ($q_2\approx0.30$), setting the ratio by the lowest-order formula already suppresses the micromotion shift by 470--3020, and the exact magic share depends on the relative phase of the tones by only (4--6)$\times10^{-5}$. At 1~MHz ($q_2\approx0.6$) the lowest-order suppression falls to 33--70 and the phase dependence grows to (5--6)$\times10^{-3}$, so the ratio must be set with the exact model and the phase locked. The tones must also be well separated: a 3:2 pair at 7.5 and 5~MHz, whose difference frequency of 2.5~MHz lies far below $\Omega_m$, gives a lowest-order suppression of only 31 and a phase dependence of $1.3\times10^{-2}$ at 0.5~MHz. A single tone detuned by the same range from a resonator built at the central prediction would need 53--67 times more source power for $Q=100$ and 470--600 times for $Q=300$. A widely tunable resonator~\cite{Guo2022} could also cover the range; the two-tone drive does so without changing the resonators or the trap load, and the same scan then measures $\Delta\alpha_0$ as in Sec.~\ref{sec:dalpha}. A real implementation would still have to establish the trap's secular frequencies and $q$ values, the field patterns of both tones in the actual electrodes (Proposition~\ref{prop:geom}), the rf phases and nulls (Table~\ref{tab:practical}), and the other systematics of the clock; the polarizability itself enters only through the range to be covered.

\begin{table}[tbp]
\caption{Two-tone drive for $^{226}$Ra$^+$ (10 + 4~MHz, ratio 5:2) for the calculated $\Delta\alpha_0$ and its $\pm1\sigma$ values~\cite{Sahoo2009}. Suppression: micromotion shift reduction when $V_2/V_1$ is set by the lowest-order formula, from exact harmonic balance at radial secular frequency 0.5~MHz. Last column: source-power factor for a single tone detuned from a $Q=100$ resonator at 6.19~MHz.}
\label{tab:ra}
\begin{ruledtabular}
\begin{tabular}{cccccc}
$\Delta\alpha_0$ (a.u.) & $\Omega_m/2\pi$ (MHz) & $w_2$ & $V_2/V_1$ & Suppression & Power factor\\
\hline
$-23.9$ & 5.963 & 0.767 & 0.726 & 791 & 53\\
$-22.2$ & 6.187 & 0.735 & 0.666 & 3020 & 1\\
$-20.5$ & 6.438 & 0.697 & 0.607 & 469 & 67\\
\end{tabular}
\end{ruledtabular}
\end{table}

\section{A wiring condition for geometry-independent cancellation}
\label{sec:geom}
The analysis so far used an ideal quadrupole. In a real trap the field patterns of the two tones depend on the electrodes they drive. The following result states when the cancellation survives.

Let tone $i$ drive an electrode configuration with field per volt $\mathbf e_i(\mathbf r)=-\nabla\phi_i$. By Eq.~(\ref{eq:xi}), an ion with mean position $\mathbf R$ has, at each tone, velocity $(QV_i/m\Omega_i)\,\mathbf e_i(\mathbf R)\sin(\Omega_it+\varphi_i)$ and acceleration $(QV_i/m)\,\mathbf e_i(\mathbf R)\cos(\Omega_it+\varphi_i)$.

\begin{proposition}[geometry independence]
\label{prop:geom}
To first order in the micromotion amplitude, the scalar motional shift of an ion with mean position $\mathbf R$ (set by any combination of dc, stray and space-charge fields) is
\begin{equation}
\frac{\Delta\nu}{\nu_0}=-\frac{Q^2}{4m^2c^2}\sum_iV_i^2|\mathbf e_i(\mathbf R)|^2\left(\frac{1}{\Omega_i^2}-\frac{1}{\Omega_m^2}\right).
\label{eq:local}
\end{equation}
If $|\mathbf e_2(\mathbf r)|=\lambda|\mathbf e_1(\mathbf r)|$ throughout the region occupied by ions, it vanishes for every $\mathbf R$ if and only if
\begin{multline}
V_1^2\left(\frac{1}{\Omega_1^2}-\frac{1}{\Omega_m^2}\right)\\
+\lambda^2V_2^2\left(\frac{1}{\Omega_2^2}-\frac{1}{\Omega_m^2}\right)=0 .
\label{eq:geomcond}
\end{multline}
\end{proposition}
\begin{proof}
Distinct tones are orthogonal under time averaging, so
\begin{equation*}
\langle v^2\rangle=\sum_i\frac{1}{2}\left(\frac{QV_i|\mathbf e_i|}{m\Omega_i}\right)^2,\qquad
\langle a^2\rangle=\sum_i\frac{1}{2}\left(\frac{QV_i|\mathbf e_i|}{m}\right)^2.
\end{equation*}
Substituting into Eq.~(\ref{eq:identity}) gives Eq.~(\ref{eq:local}). With $|\mathbf e_2|=\lambda|\mathbf e_1|$, Eq.~(\ref{eq:local}) equals $-Q^2|\mathbf e_1(\mathbf R)|^2/(4m^2c^2)$ times the left-hand side of Eq.~(\ref{eq:geomcond}); the prefactor is nonzero wherever micromotion exists, so the shift vanishes for all $\mathbf R$ exactly when Eq.~(\ref{eq:geomcond}) holds.
\end{proof}
For $\lambda=1$, Eq.~(\ref{eq:geomcond}) is identical to Eq.~(\ref{eq:ratio}). The first-order cancellation then holds whatever the electrode shape, the anharmonic field terms, the stray-field direction, the ion's position or the structure of a Coulomb crystal, and whether the micromotion comes from displacement or from the axial rf gradient. Proposition~\ref{prop:geom} does not by itself cover an rf phase mismatch between electrodes, which gives each tone a quadrature field pattern of its own (Sec.~\ref{S-sec:quad}), nor the $\mathcal O(q^2)$ terms, which are treated by harmonic balance (Sec.~\ref{sec:exact}). Three wirings of the two tones follow.
\begin{enumerate}
\item \emph{Same electrodes, or both balanced} ($\lambda=1$): the first-order cancellation holds everywhere.
\item \emph{Opposite unbalanced pairs} ($\phi_1=S+D$, $\phi_2=S-D$): $|\mathbf e_1|^2-|\mathbf e_2|^2=4\nabla S\cdot\nabla D$. This vanishes on the trap axis, where $\nabla D=0$, and for infinitely long rods, where $\nabla S=0$; elsewhere it leaves a residual proportional to the common-mode field.
\item \emph{Mixed} (one tone balanced, $\mathbf e_1=-\nabla D$; the other on one pair, $\mathbf e_2=-\nabla(S\mp D)$): on the axis $\mathbf e_1=0$ while $\mathbf e_2=-\nabla S\neq0$, so axial micromotion is driven by one tone alone and is not cancelled.
\end{enumerate}

\begin{figure*}[tbp]
\includegraphics[width=\textwidth]{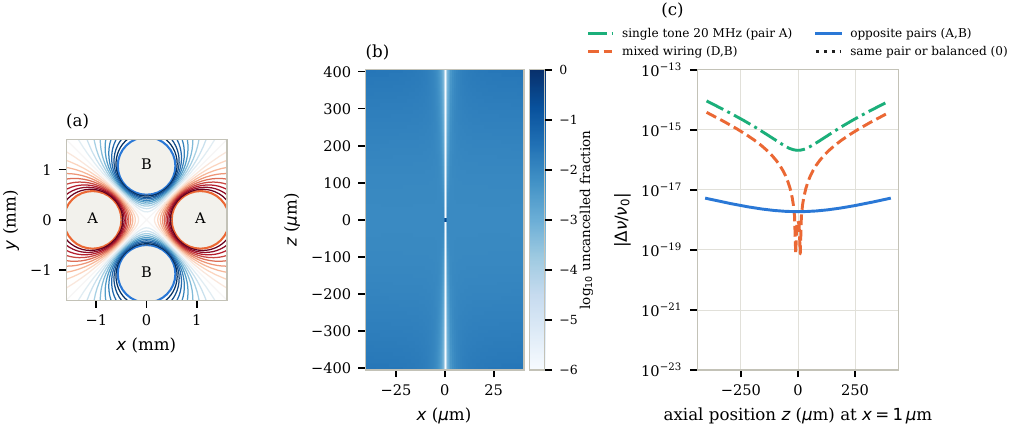}
\caption{Full electrostatic (BEM) model. (a) Cross section at $z=0$ with equipotentials of the differential potential $D=(\Phi_A-\Phi_B)/2$; the dotted circle has radius $r_0$. (b) Fraction of the first-order micromotion shift left uncancelled, $|\Delta\nu/\Delta\nu_{\rm dil}|$, in the $x$--$z$ plane, for the two tones on opposite unbalanced electrode pairs at the $^{88}$Sr$^+$ magic ratio; the same-pair and balanced wirings give zero everywhere. (c) Absolute residual along $z$ at $x=1~\mu$m for single-tone drive at 20~MHz, mixed wiring, opposite pairs, and same-pair or balanced wiring (identically zero).}
\label{fig:field}
\end{figure*}

We verified Proposition~\ref{prop:geom} with a boundary-element model of a linear trap: four round rods ($r_0=0.5$~mm, rod radius $1.1468\,r_0$, 8~mm long) and disk endcaps, solved at three mesh resolutions (quadrupole efficiency $\eta=1.0067$, phase-mismatch factor $\kappa=0.80$, axial rf curvature $\kappa_z=-0.0108$; Sec.~\ref{S-sec:bemfull}). For opposite unbalanced pairs the uncancelled fraction is zero on the axis and about 1\% elsewhere [Fig.~\ref{fig:field}(b)]; for the same-pair and balanced wirings it is zero to machine precision. To test the theory without the pseudopotential or first-order approximations, we integrated the full three-dimensional equations of motion in the computed field, with both tones, the dc endcap potential and a stray field, for an ion held 50~$\mu$m along the axis (Table~\ref{tab:traj}).

\squeezetable
\begin{table}[tbp]
\caption{Full 3-D trajectories in the BEM field ($^{88}$Sr$^+$, 20 + 8~MHz, magic ratio; mean position $x=0.14~\mu$m, $z=49.6~\mu$m).}
\label{tab:traj}
\begin{ruledtabular}
\begin{tabular}{lcccc}
Wiring & Exact & Dilation & Suppr. & Eq.~(\ref{eq:local})\\
\hline
Same pair & $-9.41\times10^{-20}$ & $-6.81\times10^{-17}$ & 724 & 0\\
Opposite & $-5.28\times10^{-20}$ & $-6.82\times10^{-17}$ & 1291 & $+4.00\times10^{-20}$\\
Mixed & $-2.524\times10^{-17}$ & $-4.13\times10^{-17}$ & 1.6 & $-2.514\times10^{-17}$\\
\end{tabular}
\end{ruledtabular}
\end{table}

Equation~(\ref{eq:local}) reproduces the time-dilation part to 0.4\%. The remaining difference, about $-9\times10^{-20}$ for all three wirings at this displacement, is the wiring-independent $\mathcal O(q^2)$ residual of Sec.~\ref{sec:exact}, which the exact model removes. With the correct wiring the micromotion shift is suppressed by about three orders of magnitude; a wiring that violates Proposition~\ref{prop:geom} gives a factor of 1.6.

\section{Requirements and costs}
\label{sec:practical}

\subsection{Static sensitivities}
Near the magic point the shift, Eq.~(\ref{eq:LO}), is linear in each control parameter. With $w_1+w_2=1$, differentiating Eq.~(\ref{eq:LO}) gives
\begin{equation}
\frac{\partial(\Delta\nu/\nu_0)}{\partial w_2}=-\,\mathcal C\,\frac{\Omega_1^2-\Omega_2^2}{\Omega_m^2}.
\label{eq:sw}
\end{equation}
Since $w_2=K_2/(K_1+K_2)$ with $K_i\propto V_i^2$, $\partial w_2/\partial\ln(V_2/V_1)=2w_1w_2$, and
\begin{equation}
\frac{\partial(\Delta\nu/\nu_0)}{\partial\ln(V_2/V_1)}=-\,2w_1w_2\,\mathcal C\,\frac{\Omega_1^2-\Omega_2^2}{\Omega_m^2}.
\label{eq:sr}
\end{equation}
A common fractional frequency offset $y$ of the quartz reference scales both $\Omega_i$ by $(1+y)$ with the voltages fixed; then $w_i$ is unchanged, $\sum_iw_i\Omega_i^2$ scales as $(1+y)^2$, and at the magic point
\begin{equation}
\frac{\partial(\Delta\nu/\nu_0)}{\partial y}=+\,2\,\mathcal C .
\label{eq:sy}
\end{equation}
For the $^{88}$Sr$^+$ design at $E_s=1$~V/m, Eq.~(\ref{eq:sr}) gives $1.35\times10^{-19}$ per unit $\ln(V_2/V_1)$, so a ratio error of $10^{-3}$ produces $1.3\times10^{-22}$; for $^{40}$Ca$^+$ the coefficient is $4.8\times10^{-19}$. The frequency sensitivity, Eq.~(\ref{eq:sy}), is the same as for a single-tone trap near magic: a modest oven-controlled crystal oscillator with $|y|<10^{-8}$ contributes below $10^{-26}$, and the tone ratio is fixed exactly by the synthesis chain. In contrast to the local oscillator of a microwave ion standard, where quartz phase noise limits stability through the Dick effect~\cite{Dick1987}, the frequency stability of the quartz reference is irrelevant here; what matters is the stability of the amplitude ratio.

\subsection{Further requirements and costs}
Table~\ref{tab:practical} summarizes the remaining effects of a real trap and drive; each is derived in the Supplemental Material. Figure~\ref{fig:imperf} shows two of them: axial dc confinement moves the exact magic ratio only slightly, for either stray-field direction [panel (a)], whereas an rf phase mismatch on one tone gives a shift comparable to that of a single-tone trap at 20~MHz, which equal mismatches on both tones cancel [panel (b)]. Two further effects are worth stating here. First, the rf nulls of the two tones need not coincide: lead inductance makes the rod-to-rod amplitude imbalance frequency dependent, which separates the nulls by $\Delta x$ and makes the magic-point shift linear in the ion's displacement $u$, $\Delta\nu/\Delta\nu_{\rm dil}\simeq2\beta\Delta x/u$ with $\beta=w_2|1-\Omega_2^2/\Omega_m^2|$; each null can be located from its own micromotion sideband and the leads trimmed. Second, the rf dissipation depends on the baseline: the 20 + 8~MHz design dissipates 1.24--1.91 times as much as a single tone at $\Omega_m$ but only 0.44--0.46 times as much as a single tone at 20~MHz, for the same radial confinement. The extra heat raises the trap temperature and hence the blackbody shift, by $7.6\times10^{-18}$ per kelvin for $^{88}$Sr$^+$. If the temperature rise scales with dissipated power, this can offset the EMM benefit of a balanced 20 + 8~MHz design unless the trap is low-loss; a weak trim tone adds little.

\begin{figure}[tbp]
\includegraphics[width=\columnwidth]{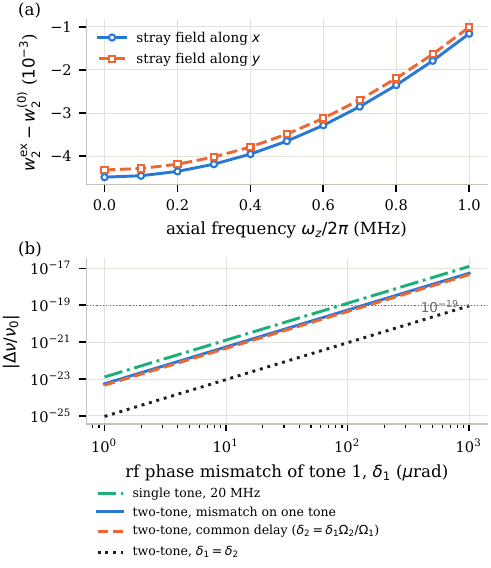}
\caption{Trap imperfections for the $^{88}$Sr$^+$ 20 + 8~MHz design. (a) Offset of the exact magic stiffness fraction versus axial frequency, for stray fields along $x$ and $y$. (b) Shift from rf-phase-mismatch micromotion ($\kappa=1$, $r_0=0.5$~mm). A mismatch on one tone gives a shift comparable to a single-tone trap at 20~MHz. Equal mismatches on both tones cancel by a factor of 59, while a common cable delay does not cancel.}
\label{fig:imperf}
\end{figure}

\begin{table}[tbp]
\squeezetable
\caption{Requirements and costs of the two-tone drive ($^{88}$Sr$^+$, 20 + 8~MHz unless noted; ``trim'': 14.242~MHz main tone plus a weak 35.6~MHz tone, Sec.~\ref{sec:example}). Shifts are for $10^{-19}$-level targets.}
\label{tab:practical}
\begin{ruledtabular}
\begin{tabular}{p{0.30\columnwidth}p{0.47\columnwidth}p{0.15\columnwidth}}
Effect & Requirement or cost & Details\\
\hline
Amplitude ratio & $10^{-3}$ gives $1.3\times10^{-22}$ at 1~V/m & Eq.~(\ref{eq:sr})\\
Quartz frequency & irrelevant ($<10^{-26}$ for $|y|<10^{-8}$) & Eq.~(\ref{eq:sy})\\
Rod-to-rod rf phase & ${\lesssim}170~\mu$rad per tone; equal errors cancel to first order (residual $1/59$); realistic leads give 2--6~$\mu$rad & Sec.~\ref{S-sec:quad}\\
Rod-to-rod delay & ${\lesssim}1.5$~ps, i.e.\ ${\lesssim}190~\mu$rad at 20~MHz (${\approx}0.3$~mm of coax at velocity factor 0.66) & Sec.~\ref{S-sec:quad}\\
Null mismatch & ${\lesssim}8$~nm (20 + 8~MHz), 150~nm (trim) for $10^{-20}$ at 107~V/m & Sec.~\ref{S-sec:match}\\
Axial dc confinement & no effect on the magic condition at lowest order & Sec.~\ref{S-sec:axial}\\
Amplitude noise & heating $\propto\sum w_i^2$: 0.51 of single tone for equal noise & Sec.~\ref{S-sec:heat}\\
Feed network & dual-resonant tank: 0.10 and 0.035~W; 21--26~dB noise rejection 1~MHz off & Sec.~\ref{S-sec:feed}\\
RF dissipation & 1.24--1.91$\times$ a single tone at $\Omega_m$, 0.44--0.46$\times$ one at 20~MHz (trim 1.06--1.25$\times$ the 14.242~MHz tone); blackbody $7.6\times10^{-18}$/K & Sec.~\ref{S-sec:diss}\\
RF magnetic field & $\langle B^2\rangle\times1.64$ relative to a single tone at $\Omega_m$ (trim 1.11); keep $\Omega_i$, $2\Omega_i$, $\Omega_1\pm\Omega_2$ off magnetic resonances & Sec.~\ref{S-sec:acz}\\
\end{tabular}
\end{ruledtabular}
\end{table}

\section{Worked example: an operating multi-ion clock}
\label{sec:example}
To quantify what the scheme offers an existing clock, we apply it to the parameters of the multi-ion $^{88}$Sr$^+$ clock of Ref.~\cite{Multiion2026}. That clock drives its linear trap at $\Omega_1/2\pi=14.242$~MHz, slightly below $\Omega_m/2\pi=14.392$~MHz, with single-ion secular frequencies $2\pi\times\{840,1030,720\}$~kHz. It reports residual rf fields of up to 107~V/m at the ions and an EMM contribution of $-0.3(0.9)\times10^{-19}$ to a total systematic uncertainty of $5.3\times10^{-19}$.

\emph{Single-tone baseline.} For an rf field amplitude $E$ at $\Omega_1$, Eq.~(\ref{eq:identity}) gives a time-dilation part $-(QE/m\Omega_1)^2/4c^2$ and a total shift reduced by $1-\Omega_1^2/\Omega_m^2=0.0207$, a suppression factor of 48 with the polarizability of Ref.~\cite{Lindvall2025PRL}. At $E=107$~V/m this gives $-4.79\times10^{-18}$ and $-9.9\times10^{-20}$, which reproduces the reported EMM uncertainty of $0.9\times10^{-19}$.

\emph{Two-tone upgrade.} Because $\Omega_1<\Omega_m$, the added tone must lie above $\Omega_m$. A 5:2 commensurate tone at $\Omega_h=\tfrac52\Omega_1=2\pi\times35.6$~MHz reaches the magic condition, Eq.~(\ref{eq:ratio}), with a stiffness share of only
\begin{equation}
w_h=\frac{\Omega_m^2-\Omega_1^2}{\Omega_h^2-\Omega_1^2}=4.0\times10^{-3},
\label{eq:example}
\end{equation}
corresponding to an amplitude ratio $V_h/V_1=\sqrt{w_h/(1-w_h)}\,(\Omega_h/\Omega_1)=0.16$.
The existing resonator and drive are unchanged; the added tone is weak ($q_h\approx0.004$) and, if applied to the same electrodes (Proposition~\ref{prop:geom}), cancels displacement and axial micromotion alike. It raises the rf dissipation by 6\% (dielectric) to 25\% (conductor) and leaves the parametric heating essentially unchanged ($w_1^2+w_h^2=0.992$).

\emph{Result.} Exact harmonic-balance calculations at the clock's radial frequencies, with the stray-field displacement adjusted to give 107~V/m, are summarized in Table~\ref{tab:example}. At the lowest-order setting, Eq.~(\ref{eq:example}), the EMM shift falls from $-9.9\times10^{-20}$ to $+6.6\times10^{-21}$ ($\omega/2\pi=0.84$~MHz) or $+9.9\times10^{-21}$ (1.03~MHz), a suppression of 490--730 instead of 48, independent of tone phase. Setting the ratio with the exact model removes this residual. What remains is set by the knowledge of $\Omega_m$ itself: the relative uncertainty of $\Delta\alpha_0$ in Ref.~\cite{Lindvall2025PRL}, $4\times10^{-4}$, gives $2\times10^{-4}$ in $\Omega_m$ and a floor of $2\times10^{-21}$ at 107~V/m, the same for single- and two-tone drive. The amplitude-ratio sensitivity is $0.041$ of the time-dilation part per unit $\ln(V_h/V_1)$, so a ratio stable to $10^{-3}$ contributes $2\times10^{-22}$.

\begin{table}[tbp]
\squeezetable
\caption{Two-tone upgrade of the clock of Ref.~\cite{Multiion2026} by a 35.6~MHz tone with $V_h/V_1=0.16$ (rf field 107~V/m at the ions; floor set by the uncertainty of $\Delta\alpha_0$).}
\label{tab:example}
\begin{ruledtabular}
\begin{tabular}{lccc}
 & Single tone & Two tones & Two tones\\
 & (14.242~MHz) & (lowest order) & (exact model)\\
\hline
EMM shift & $-9.9\times10^{-20}$ & $+(0.7$--$1.0)\times10^{-20}$ & ${\approx}0$\\
Uncertainty floor & --- & --- & $2\times10^{-21}$\\
Suppression & 48 & 490--730 & ${\approx}2400$\\
Field for $10^{-19}$ & 107~V/m & 310--360~V/m & ${\approx}760$~V/m\\
\end{tabular}
\end{ruledtabular}
\end{table}

\emph{What this means.} Two quantities must be kept apart. The EMM uncertainty of this clock would fall from $0.9\times10^{-19}$ to ${\lesssim}0.1\times10^{-19}$, a large improvement in that one systematic. The total systematic uncertainty, $5.3\times10^{-19}$, is dominated by other terms; removing the EMM contribution in quadrature changes it only to $5.2\times10^{-19}$. The added tone also has a cost: if the trap temperature rise scales with dissipated power, the 6\% extra (dielectric) dissipation shifts the blackbody correction by $(0.4$--$1.0)\times10^{-18}$ for typical rises of 0.8--2.1~K~\cite{Dolezal2015}, and by up to $4\times10^{-18}$ if conductor loss dominates (25\%). This shift is corrected, not left in the budget, but its uncertainty must be included in the thermal evaluation. If the clock's resonator has $Q\approx100$, simply driving the single tone at $\Omega_m$ off resonance needs about five times more source power and is the simpler route. The value of the trim tone for this clock therefore lies in field headroom (the tolerable rf field at fixed EMM uncertainty grows from 107~V/m to 310--760~V/m, which matters for longer crystals~\cite{Arnold2015,Keller2019,Leibrandt2022}), in electronic tracking of the magic condition, and in the $\Delta\alpha_0$ measurement of Sec.~\ref{sec:dalpha}. The analysis uses the clock's published operating parameters, not its field geometry.

\section{Discussion}
\label{sec:disc}

\subsection{When to use two tones}
\label{sec:compare}
Table~\ref{tab:compare} compares the two-tone trap with a single-tone trap driven exactly at $\Omega_m$ and with a single-tone trap at a fixed frequency away from it.

\begin{table*}[tbp]
\caption{Two-tone drive compared with single-tone drive ($^{88}$Sr$^+$, radial $\omega/2\pi=1$~MHz). Dissipation and $\langle B^2\rangle$ are relative to a single tone at $\Omega_m$ with the same radial confinement.}
\label{tab:compare}
\begin{ruledtabular}
\begin{tabular}{p{0.21\textwidth}p{0.23\textwidth}p{0.23\textwidth}p{0.25\textwidth}}
Property & Single tone at $\Omega_m$ & Single tone at fixed $\Omega\neq\Omega_m$ & Two tones, $\Omega_2<\Omega_m<\Omega_1$\\
\hline
Displacement EMM shift & cancelled (residual $\mathcal O(q^2)$) & factor $|1-\Omega^2/\Omega_m^2|^{-1}$, e.g.\ ${\approx}53$ at 14.242~MHz~\cite{Multiion2026} & cancelled (residual $\mathcal O(q^2)$)\\
Reaching $\Omega_m$ & resonator built and tuned to $\Omega_m$ & detuning: power $\times[1+(2Q\delta)^2]$, practical within ${\sim}1.5$ bandwidths & any $\Omega_m$ between the tones, by $V_2/V_1$\\
Scan, servo, $\Delta\alpha_0$ & mechanical retuning & within a bandwidth & electronic, over the whole range between the tones\\
Phase-mismatch micromotion & cancelled for any $\delta$ & ${\approx}110~\mu$rad (20~MHz) & ${\approx}170~\mu$rad per tone; equal errors cancel\\
RF dissipation, $\langle B^2\rangle$ & reference (1) & 2.7--4.4, 3.7 at 20~MHz & 1.24--1.91, 1.64 (trim: 1.06--1.25, 1.11)\\
Hardware & one drive chain & one drive chain & two chains from one reference; wiring rule\\
\end{tabular}
\end{ruledtabular}
\end{table*}

\emph{A single tone driven off its resonator.} A resonator of quality factor $Q$ at $\Omega_r$, driven at $\Omega=\Omega_r(1+\delta)$, delivers a voltage reduced by $[1+(2Q\delta)^2]^{-1/2}$, so the same trap voltage needs $1+(2Q\delta)^2$ times more source power; the dissipation in the trap is unchanged. For the 14.242~MHz clock ($\delta=1.05\%$) the factor is 5.4 for $Q=100$ and 41 for $Q=300$. Within about 1.5 bandwidths ($2Q|\delta|\lesssim3$), detuning a single tone is the simplest way to reach $\Omega_m$, and its frequency can be servoed electronically.

\emph{Where two tones are the better choice.} When $\Omega_m$ lies several bandwidths from the available resonator, as for a resonator built for another species or when $\Omega_m$ is not yet known to within a bandwidth (for $^{226}$Ra$^+$ the theoretical uncertainty spans 4--11 bandwidths, Sec.~\ref{sec:ra}); when the magic condition must be scanned or servoed over more than a bandwidth, in particular to measure $\Delta\alpha_0$ with calibrations different from those of a frequency sweep, at the same statistical precision; and when per-tone phase tolerances must be relaxed relative to a fixed, non-magic single tone.

\emph{Where a single tone at $\Omega_m$ remains better.} If a resonator at $\Omega_m$ exists, the single tone is simpler and in some respects superior: it cancels phase-mismatch micromotion of any size, needs one drive chain and no wiring rule, and dissipates 1.2--1.9 times less rf power with 1.1--1.6 times less rf magnetic field. The two-tone trap does not cancel the displacement shift better than an ideal magic drive. For ions with a low magic frequency, such as Ba$^+$ ($\Omega_m/2\pi\approx3.6$~MHz~\cite{Jayjong2026}), two tones add tunability but no confinement, and for ions with $\Delta\alpha_0>0$ neither scheme can cancel the shift [Eq.~(\ref{eq:bound})].

\subsection{Limitations and experimental test}
The trap fields were computed for an idealized electrode structure; machining tolerances, patch potentials and the material properties of a particular trap enter through the same quantities ($\mathbf e_i$, $\kappa$, $\kappa_z$), which an experiment measures through the micromotion sidebands at $\Omega_1$ and $\Omega_2$~\cite{Keller2015}. Because the cancellation does not depend on the size or direction of the stray field, slow drifts of patch potentials enter only through the already suppressed residual. In practice the knowledge of $\Omega_m$ itself, set by the uncertainty of $\Delta\alpha_0$, limits the cancellation (Sec.~\ref{sec:example}). The tensor shift is removed by Zeeman averaging as for a single tone, and intrinsic micromotion from thermal motion has the same per-tone structure as EMM and cancels under the same condition. The scheme has not been demonstrated; the closest experiment, a dual-frequency trap holding a nanoparticle and Ca$^+$~\cite{Bykov2024}, applied the tones to opposite electrode pairs, for which Proposition~\ref{prop:geom} predicts an off-axis residual of about 1\%.

\emph{Experimental test.} The first test would use a single $^{40}$Ca$^+$ or $^{88}$Sr$^+$ ion in an existing linear trap, adding a 5:2 slow tone on the same electrodes through a feed such as that of Sec.~\ref{S-sec:feed}. The EMM shift would be measured against an interleaved low-EMM reference while $V_2/V_1$ is scanned. With $E_s=300$~V/m at $\omega/2\pi=1$~MHz the shift changes by $-2.4\times10^{-14}$ per unit $w_2$, so a scan of $\pm0.006$ spans $\pm1.5\times10^{-16}$, which a clock with $10^{-15}/\sqrt{\tau}$ instability resolves to $6\times10^{-17}$ in 1000~s per point (both configurations). Four predictions can be tested in turn:
\begin{enumerate}
\item the shift is linear in $w_2$, with a zero at the exact magic fraction (0.5696 for $^{88}$Sr$^+$). This differs from the lowest-order value 0.5741 by much more than the $10^{-4}$-level resolution of a two-day campaign (Table~\ref{tab:dalpha}), so the exact theory itself is tested;
\item for 5:2 tones the zero does not move with the relative phase $\varphi$;
\item for 2:1 tones it moves as $\cos2\varphi$, with the amplitude $\pm0.031$ in $w_2$ predicted by Eq.~(\ref{eq:closed}) at 1~MHz;
\item the micromotion sidebands at $\Omega_1$ and $\Omega_2$ vanish at the same ion position, which verifies the wiring condition of Proposition~\ref{prop:geom}.
\end{enumerate}

\section{Conclusion}
\label{sec:concl}
A Paul trap driven by two commensurate, quartz-referenced rf tones acts, for micromotion clock shifts, like a single-tone trap at an effective frequency $\Omega_{\rm eff}$ that is set by the amplitude ratio and measured from secular frequencies. The magic condition of negative-polarizability ion clocks can therefore be reached, scanned and servoed electronically over the whole range between the tones, rather than within a resonator bandwidth. Exact calculations confirm the lowest-order theory, with suppression factors of 141 for $^{88}$Sr$^+$ and 215 for $^{40}$Ca$^+$ at 5:2 when the ratio is set by the lowest-order formula, and with a residual that harmonic balance computes and removes. The most direct applications are ions whose magic frequency is known only from theory, for which a $^{226}$Ra$^+$ design illustrates coverage of a theoretical uncertainty spanning several resonator bandwidths, and an electronic measurement of $\Delta\alpha_0$, and hence of the blackbody coefficient. In a simulated two-day campaign this reaches $3\times10^{-4}$, the same statistical precision as a frequency sweep under identical conditions, without a tunable resonator and with different dominant calibrations, so that the two methods are complementary.

The method has clear limits. Within one or two resonator bandwidths of $\Omega_m$, detuning a single tone is simpler; where a resonator at $\Omega_m$ exists, a single tone remains the better choice, being immune to phase-mismatch micromotion and dissipating less rf power. Two tones need a wiring that gives both proportional field patterns, a stable amplitude ratio, matched rf phases and coincident rf nulls, and they add rf dissipation that must be included in the blackbody evaluation.

The new results are: (1) the second rf tone as an electronic, servoable magic drive with the measurable effective frequency of Eq.~(\ref{eq:Oeffsec}); (2) an amplitude-ratio protocol for $\Delta\alpha_0$ with a full simulated uncertainty budget and a like-for-like comparison with frequency sweeps; (3) a commensurability theory, consisting of the closed form for the 2:1 bias, Eq.~(\ref{eq:closed}), and the minimal order $q^{N_1+N_2-2}$ of phase-dependent errors (Proposition~\ref{prop:comm}); (4) the wiring condition for geometry-independent first-order cancellation (Proposition~\ref{prop:geom}); and (5) the requirements and costs of the drive electronics. They rest on a general, waveform-independent form of the motional shift (Proposition~\ref{prop:kin}).

\appendix

\section{Numerical methods}
\label{app:num}
Exact shifts were computed by harmonic balance, Eq.~(\ref{eq:hb}), with truncation $M=60$ (converged to better than $10^{-13}$), and checked by time-domain integration. Stability maps use Floquet monodromy matrices and Lyapunov exponents, and the trap fields a boundary-element solution checked at six mesh resolutions. Details, convergence data and the parameters of every calculation are given in the Supplemental Material.

These checks establish that the equations of the model are solved accurately: harmonic-balance truncation, integration tolerances, root finding, trajectory averaging, stability grids and boundary-element discretization. They do not establish that the model contains every physical effect. The physical assumptions are stated where they are made: idealized or computed electrode fields, the wiring and phases of the tones, the noise model of the Monte Carlo simulation, and the neglect of effects such as patch potentials, machining errors and the temperature dependence of trap materials.

\section{Code availability}
\label{app:code}
MATLAB scripts that reproduce every figure and every number in this paper and its Supplemental Material are available from the author upon reasonable request. They comprise one script per figure panel, named by figure number, and one script per simulation, including the harmonic-balance magic-point calculation, the boundary-element trap model, the three-dimensional trajectories and the Monte Carlo simulation of the $\Delta\alpha_0$ campaign, together with all parameter values used. They require base MATLAB (R2018b or later) and no toolboxes. The code is not deposited in a public repository; requests should be addressed to the author at the e-mail address given above.

\bibliography{refs}

\end{document}


\title{Supplemental Material for ``Electronically tunable magic drive for trapped-ion clocks using two-tone Paul traps''}

\author{Varun Saxena}
\email{varunsaxena@fot.du.ac.in}
\affiliation{Department of Electronics and Communication Engineering, Faculty of Technology, University of Delhi, Delhi 110007, India}

\begin{abstract}
This Supplemental Material gives the stability analysis, the full treatment of trap imperfections, the boundary-element trap model, the drive electronics and feed network, and the numerical methods.
\end{abstract}

\maketitle

Equation, figure, table and section numbers without the prefix S refer to the main text. All numbers are for the $^{88}$Sr$^+$ 20 + 8~MHz design of Table~\ref{M-tab:design} with radial secular frequency $\omega/2\pi=1$~MHz unless stated otherwise.

\section{Stability and combination resonances}
\label{sec:stab}
Stability follows from the monodromy matrix $\mathsf M$ of the homogeneous form of Eq.~(\ref{M-eq:eom}) over one period $2\pi/\Omega_0$: since $\det\mathsf M=1$, the Floquet multipliers $\lambda_\pm$ satisfy $\lambda^2-(\mathrm{tr}\,\mathsf M)\lambda+1=0$, and the motion is bounded if $|\mathrm{tr}\,\mathsf M|<2$ in both $x$ and $y$~\cite{MagnusWinkler1966}. Figure~\ref{M-fig:stab} shows the stable region in the $(q_1,q_2)$ plane for 5:2 tones with $a=0$. On the $q_2$ axis it ends near the single-tone Mathieu limit $q_2\approx0.91$. Along the $q_1$ axis it is first interrupted near $q_1\approx0.53$, where the fast-tone secular frequency reaches $\Omega_0=\Omega_1/5$ and the parametric condition $2\omega=2\Omega_0$ is met. Narrow unstable tongues open from every such point $2\omega=n\Omega_0$ as $q_2$ increases~\cite{Trypogeorgos2016,Foot2018}. Both design points lie deep in the stable region, below the first tongue.

\begin{figure}[tbp]
\includegraphics[width=\columnwidth]{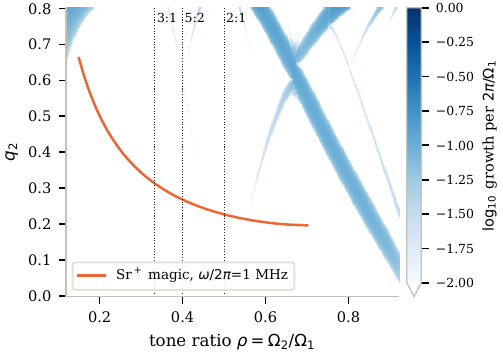}
\caption{Largest Lyapunov exponent of Eq.~(\ref{M-eq:eom}) versus tone ratio $\rho=\Omega_2/\Omega_1$ and $q_2$, at the $^{88}$Sr$^+$ design value $q_1=0.092$. Blue tongues are parametric (combination) resonances; white regions are stable, i.e.\ growth below $10^{-2}$ per period, the resolution of the 500-period integration. The orange curve is the $^{88}$Sr$^+$ magic condition at $\omega/2\pi=1$~MHz with $\Omega_1/2\pi=20$~MHz. Vertical lines mark the 3:1, 5:2 and 2:1 ratios.}
\label{fig:tongues}
\end{figure}

For incommensurate or arbitrary ratios we computed the largest Lyapunov exponent (Fig.~\ref{fig:tongues}). The instability tongues follow the parametric conditions $2\omega/k=|n_1\Omega_1\pm n_2\Omega_2|$; they are the combination resonances noted in co-trapping studies~\cite{Trypogeorgos2016,Mikhailovskii2025}. The $^{88}$Sr$^+$ magic trajectory at $\omega/2\pi=1$~MHz runs through the stable background for $0.15<\rho<0.7$ and crosses only very narrow features. Quartz-referenced synthesis keeps $\rho=\Omega_2/\Omega_1$ exactly at its design value, so a resonance cannot drift into the operating point.

\section{Trap imperfections}
\label{sec:imperf}
This section adds the effects a real linear trap brings: axial dc confinement, which also acts radially; micromotion from an rf phase mismatch between electrodes, which no dc voltage can compensate; axial micromotion; and the rf power dissipated by the second tone. All numbers refer to the $^{88}$Sr$^+$ 20 + 8~MHz design with $\omega/2\pi=1$~MHz rf confinement. Higher multipole components of the trap field (hexapole, octopole, decapole) shift the secular frequencies of a dual-frequency trap with amplitude and produce nonlinear resonances~\cite{Ghosh2023TPS,Kansal2024Multi}; for a laser-cooled ion near the trap axis they are negligible for the clock shift, and the boundary-element model of Sec.~\ref{sec:bemfull} includes them exactly. Excess micromotion from stray fields and electrode potential mismatch in a dual-frequency trap was analyzed for the particle dynamics in Ref.~\cite{Kansal2023EMM}; here we treat its clock shifts.

\subsection{Axial confinement and stray-field direction}
\label{sec:axial}
In a linear trap the dc endcap potential that gives axial frequency $\omega_z$ also adds $k_0=-\omega_z^2/2$ to both radial equations, while the rf terms enter $x$ and $y$ with opposite signs. At lowest order neither affects the magic condition, Eq.~(\ref{M-eq:Oeff}), which contains only the rf stiffness contributions $K_1$ and $K_2$. We checked this with the exact harmonic-balance model, extended to include $k_0$ and either sign of the rf terms, for $0\le\omega_z/2\pi\le1$~MHz [Fig.~\ref{M-fig:imperf}(a)]. The exact magic fraction moves from $-4.5\times10^{-3}$ to $-1.2\times10^{-3}$ relative to the lowest-order value as $\omega_z$ increases, and the $x$ and $y$ results differ by less than $2\times10^{-4}$. At the lowest-order setting the residual shift stays between $-1.17\times10^{-21}$ and $-1.37\times10^{-21}$ for both axes, $\omega_z/2\pi=0$ or 0.8~MHz, and $\varphi=0$ or $\pi/2$. Because $x$ and $y$ share one magic condition, a stray field in any radial direction is cancelled at the same amplitude ratio.

\subsection{Phase-mismatch (quadrature) micromotion}
\label{sec:quad}
Let the two rods of a pair carry $V_i\cos\Omega_it$ and $V_i\cos(\Omega_it+\delta_i)$. To first order in $\delta_i$, the difference $-V_i\delta_i\sin\Omega_it$ on one rod produces at the trap center a uniform field $E_{q,i}\sin\Omega_it$ with
\begin{equation}
E_{q,i}=V_i\delta_i\,|\nabla\phi_{\rm rod}(0)|\equiv\frac{\kappa V_i\delta_i}{2r_0},
\label{eq:kappa}
\end{equation}
where $\phi_{\rm rod}$ is the potential of one rod at unit voltage and $\kappa$ is a geometric factor of order unity~\cite{Berkeland1998}; the model trap of Sec.~\ref{sec:bemfull} has $\kappa=0.80$. This field drives micromotion even for an ion exactly at the rf null. Its velocity amplitude is $QE_{q,i}/m\Omega_i$. Using $QV_i/m\Omega_i=r_0^2\sqrt{2K_i}/\eta$ and Eq.~(\ref{M-eq:spectral}),
\begin{equation}
\frac{\Delta\nu}{\nu_0}\bigg|_{q}=-\frac{\kappa^2r_0^2}{8\eta^2c^2}\sum_i\delta_i^2K_i\left(1-\frac{\Omega_i^2}{\Omega_m^2}\right).
\label{eq:quad}
\end{equation}
The weights $K_i(1-\Omega_i^2/\Omega_m^2)$ are exactly those of the magic condition, Eq.~(\ref{M-eq:LO}). This has three consequences.
(i) A mismatch on only one tone is \emph{not} cancelled. For the $^{88}$Sr$^+$ design the coefficient is $\pm5.5\times10^{-12}$\,rad$^{-2}$ ($\kappa=1$), positive for tone 1 and negative for tone 2. Keeping this below $10^{-19}$ requires $\delta_i\lesssim135~\mu$rad, or $169~\mu$rad with the computed $\kappa=0.80$; a single-tone trap at 20~MHz with the same $\omega$ requires $\delta\lesssim88~\mu$rad.
(ii) Equal mismatches on both tones, $\delta_1=\delta_2$, cancel at first order at the magic condition; the exact harmonic-balance residual is 59 times smaller than for a single-tone mismatch.
(iii) A common time delay $\tau$ between electrodes gives $\delta_i=\Omega_i\tau$, and the shift, weighted by $K_i\Omega_i^2$, does not cancel:
\begin{equation}
\frac{\Delta\nu}{\nu_0}\bigg|_{\tau}=-\frac{\kappa^2r_0^2\tau^2}{8\eta^2c^2}\sum_iK_i\Omega_i^2\left(1-\frac{\Omega_i^2}{\Omega_m^2}\right).
\label{eq:delay}
\end{equation}
The tolerance is $\tau\lesssim1.2$~ps for $10^{-19}$ ($\kappa=1$), or 1.5~ps with $\kappa=0.80$. Expressed as phases, 1.5~ps is $\Omega_1\tau=190~\mu$rad at 20~MHz and $\Omega_2\tau=75~\mu$rad at 8~MHz.
A single-tone trap driven exactly at $\Omega_m$ cancels quadrature micromotion of any size; the two-tone trap gives up part of this immunity, as any trap away from the magic frequency does, but its tolerances are looser than those of a single-tone trap at the higher of its two frequencies. The phase of each tone can be trimmed independently by minimizing its own micromotion sideband~\cite{Keller2015,TwoPhase2026}.

\subsection{Matching in practice and null mismatch}
\label{sec:match}
Suppose the two rods of a pair are fed from a common node through leads of inductance $L_\ell$ and resistance $R_\ell$, and each rod has capacitance $C_r$. The rod voltage is $V_{\rm node}/(1-\Omega_i^2L_\ell C_r+i\Omega_iR_\ell C_r)$. A lossless lead therefore causes no phase shift, and the rod-to-rod phase difference is $\delta_i\approx\Omega_i\,\Delta(R_\ell C_r)$. For $L_\ell=20$~nH, $C_r=5$~pF, $R_\ell=0.05~\Omega$ at 20~MHz and a 5--20\% asymmetry between the rods, $\delta_1=1.6$--$6.3~\mu$rad and $\delta_2=0.4$--$1.6~\mu$rad, far inside the 170~$\mu$rad tolerance.

A pure delay arises from unequal electrical path lengths to the two rods. For illustration, 1.5~ps is the delay of about 0.3~mm of coaxial cable with velocity factor 0.66. This length is only an equivalent: connectors, the feed network and the electrode loading add their own frequency-dependent phases. The requirement is therefore on the rod-to-rod delay, or on the phase difference at each tone given above, as installed; it should be measured and trimmed in situ, for example by nulling each tone's quadrature micromotion sideband.

The same asymmetry produces an in-phase imbalance $\epsilon_i\approx\Omega_i^2\,\Delta(L_\ell C_r)$, which moves the rf null of tone $i$ by $\epsilon_i\kappa r_0/2\eta$. A frequency-independent imbalance, for example from machining, moves both nulls together and is removed by the usual dc compensation. The frequency-dependent part separates the two nulls by $\Delta x=\kappa r_0(\epsilon_1-\epsilon_2)/2\eta$, which is 13--53~nm for the asymmetries above with 20 + 8~MHz tones. With the ion a distance $u\gg\Delta x$ from the nulls, the magic-point shift is then linear rather than quadratic in $u$:
\begin{equation}
\frac{\Delta\nu}{\Delta\nu_{\rm dil}}\simeq\frac{2\beta\,\Delta x}{u},\qquad \beta=w_2\left|1-\frac{\Omega_2^2}{\Omega_m^2}\right|.
\label{eq:nullmis}
\end{equation}
Here $\beta=0.40$ for 20 + 8~MHz and $0.021$ for the trim design of Sec.~\ref{M-sec:example}. At a residual field of 107~V/m ($u=3.0~\mu$m at $\omega/2\pi=1$~MHz), the result is $(1.7$--$6.7)\times10^{-20}$ for 20 + 8~MHz and $(0.3$--$1.1)\times10^{-20}$ for the trim design. Keeping it below $10^{-20}$ requires $\Delta x\lesssim8$~nm and 150~nm, respectively. The null of each tone can be located separately from its own micromotion sideband, and the leads trimmed to bring the nulls together.

\subsection{Axial micromotion}
Finite rod length and misalignment leave an axial rf field gradient, $E_{z,i}=-\kappa_zV_iz/r_0^2$ for an unbalanced drive, where $\kappa_z=r_0^2\partial_z^2S$ is the on-axis curvature of the common-mode potential $S=(\Phi_A+\Phi_B)/2$. An ion displaced axially by $z_0$, as in a linear crystal, then has axial micromotion with velocity $Q\kappa_zV_iz_0/(mr_0^2\Omega_i)\propto\sqrt{K_i}$. This has the same per-tone weighting as radial EMM, so it is cancelled by the same condition, Eq.~(\ref{M-eq:Oeff}), provided $\kappa_z$ is the same for both tones. By four-fold symmetry this holds when the two tones drive equivalent electrode pairs or the same pair. Section~\ref{sec:bemfull} computes $\kappa_z=-0.0108$ for a realistic trap and gives the general condition (Proposition~\ref{M-prop:geom}).

\subsection{RF dissipation and blackbody shift}
\label{sec:diss}
For a trap of capacitance $C$, dielectric loss is $P_d=\tfrac12\Omega CV^2\tan\delta_d$, and conductor loss is $P_c=\tfrac12I^2R_s$ with $I=\Omega CV$ and $R_s\propto\sqrt\Omega$ (skin effect), so $P_d\propto V^2\Omega$ and $P_c\propto V^2\Omega^{5/2}$. For the same radial confinement ($\omega/2\pi=1$~MHz) the two-tone design needs $V_1=166$~V and $V_2=77$~V, whereas a single tone needs 254~V at 20~MHz or 183~V at the magic frequency of 14.39~MHz. Relative to the 20~MHz single tone, the two-tone drive dissipates 0.46 times as much dielectric power and 0.44 times as much conductor power. Relative to a single tone at $\Omega_m$, it dissipates 1.24 and 1.91 times as much. The resulting trap heating, and hence the blackbody-shift penalty, therefore lies between that of an ideal magic-frequency trap and that of a trap driven at the higher tone alone.

To put this in clock terms, the blackbody shift of $^{88}$Sr$^+$ at 300~K is $5.67\times10^{-16}$ from $\Delta\alpha_0$ (static limit), and it changes by $7.6\times10^{-18}$ per kelvin. Finite-element models validated by thermal imaging give effective temperature rises of 0.8--2.1~K at the ion for operational traps~\cite{Dolezal2015}, and a trap designed for low loss reached $0.14(14)$~K~\cite{NisbetJones2016}; dielectric loss in the insulators was the dominant heating mechanism there. If the temperature rise scales with dissipated power, the balanced 20 + 8~MHz design adds 24\% (dielectric) to 91\% (conductor) of that rise compared with a single tone at $\Omega_m$:
\begin{itemize}
\item 0.03--0.13~K, or $(0.3$--$1.0)\times10^{-18}$, for the low-loss trap;
\item 0.2--1.9~K, or $(1.5$--$14)\times10^{-18}$, for the others.
\end{itemize}
This is a shift that thermometry must capture, and its uncertainty can exceed the EMM benefit unless the trap is low-loss. A weak trim tone (Sec.~\ref{M-sec:example}) adds only 6\% (dielectric) to 25\% (conductor), i.e.\ 0.008--0.13~K for dielectric-dominated heating.

\subsection{RF magnetic fields}
\label{sec:acz}
Unbalanced rf currents in the electrodes produce an oscillating magnetic field at the ion. Where it has been quantified it is typically a few $\mu$T~\cite{Gan2018}, and it has been measured in a clock with its direction resolved~\cite{Marshall2025}. Its shift scales with $\langle B^2\rangle$, the coefficient depending on the ion's level structure~\cite{Gan2018}. The current of tone $i$ is $I_i=\Omega_iC V_i$, and for a given stiffness $V_i\propto\Omega_i\sqrt{K_i}$, so $\langle B_i^2\rangle\propto K_i\Omega_i^4$. Relative to a single tone at $\Omega_m$ with the same confinement and current paths, a two-tone drive multiplies $\langle B^2\rangle$ by
\begin{equation}
R_B=\sum_iw_i\frac{\Omega_i^4}{\Omega_m^4}.
\label{eq:RB}
\end{equation}
$R_B=1.64$ for $^{88}$Sr$^+$ at 20 + 8~MHz, 1.36 for $^{40}$Ca$^+$ at 30 + 12~MHz and 1.11 for the trim design. It is 0.44 relative to a single tone at 20~MHz.

Two further points follow from the presence of two tones. First, the drive now contains lines at $\Omega_i$, $2\Omega_i$ and $\Omega_1\pm\Omega_2$ (8, 12, 16, 20, 28 and 40~MHz for the $^{88}$Sr$^+$ design), none of which may coincide with a magnetic-dipole interval of the ion at the chosen bias field. Second, the field of each tone appears at its own frequency and can be measured separately, for example by the sideband and Autler--Townes methods of Ref.~\cite{Gan2018}.

\section{Full electrostatic model}
\label{sec:bemfull}
\subsection{Boundary-element formulation}
The electrodes $\Gamma=\bigcup_e\Gamma_e$ are perfect conductors carrying surface charge $\sigma$, so that
\begin{equation}
\phi(\mathbf r)=\frac{1}{4\pi\varepsilon_0}\int_\Gamma\frac{\sigma(\mathbf r')\,dS'}{|\mathbf r-\mathbf r'|},\qquad \phi\big|_{\Gamma_e}=V_e .
\label{eq:bie}
\end{equation}
This first-kind Fredholm equation is discretized with piecewise-constant panels and collocation at panel centers, $\sum_jG_{ij}\sigma_j=V_i$, with $G_{ij}=\int_{\Gamma_j}dS'/|\mathbf r_i-\mathbf r'|$ in units with $4\pi\varepsilon_0=1$. The self term of a flat $2p\times2q$ rectangle is
\begin{equation}
G_{ii}=4\big[p\,\mathrm{arcsinh}(q/p)+q\,\mathrm{arcsinh}(p/q)\big],
\label{eq:self}
\end{equation}
and near interactions use Gauss quadrature (see the numerical details below). Solving with unit voltage on each electrode in turn gives basis potentials $\Phi_e$, from which any drive follows by superposition. The model trap [Fig.~\ref{M-fig:field}(a)] has four rods of radius $a=1.1468\,r_0$ with $r_0=0.5$~mm, the ratio that cancels the 12-pole term for round rods; the rods are 8~mm long, and on-axis disk endcaps of radius 0.4~mm sit at $z=\pm1.5$~mm.

\subsection{Validation and trap parameters}
Table~\ref{tab:bem} lists the extracted parameters at six mesh resolutions, together with an independent two-dimensional solution for infinite rods. The differential potential $D=(\Phi_A-\Phi_B)/2$ is fitted along $x$ as $D=c_2u^2+c_6u^6+c_{10}u^{10}$ ($u=x/r_0$), so that $\eta=2c_2$. The 2-D model reproduces the vanishing 12-pole term at $a/r_0=1.1468$ ($c_6/c_2=-1.5\times10^{-4}$, against $+1.0\times10^{-2}$ at $a/r_0=1$). In 3-D the quadrupole efficiency $\eta$, the phase-mismatch factor $\kappa=2r_0|\nabla\phi_{\rm rod}(0)|$, the axial rf gradient $\kappa_z$ and the endcap curvature $\kappa_E=r_0^2\partial_z^2\Phi_E$ change by at most 0.35\% between the working mesh (3520 panels) and the finest (17\,952 panels), and the numerical Laplacian at the trap center vanishes to $<10^{-7}$. The 12-pole ratio $c_6/c_2$ is far more sensitive, because the 12-pole term is tiny: for $c_6/c_2=10^{-3}$ it is $6\times10^{-5}$ of the quadrupole term at $u=0.5$, comparable to the discretization error of the potential. On the three coarsest meshes it is dominated by discretization error ($3\times10^{-3}$ to $4\times10^{-4}$); on the three finest it settles monotonically at $-0.8$, $-1.7$ and $-1.9\times10^{-4}$, close to the 2-D value. A fit over $|x|\le0.8r_0$, where the 12-pole term has 6.6 times more relative weight, gives the same trend ($-0.15$, $-0.7$ and $-0.8\times10^{-4}$ on the three finest meshes). We therefore take $|c_6/c_2|\lesssim2\times10^{-4}$, with the 3-D sign and magnitude indicative rather than converged. None of the results of this paper depends on $c_6$: the per-ion maps and trajectories depend on the field pattern of each tone, which converges with $\kappa$, $\kappa_z$ and $\kappa_E$.

\squeezetable
\begin{table}[tbp]
\caption{BEM trap parameters and mesh convergence ($r_0=0.5$~mm, $a/r_0=1.1468$, $L=8$~mm, endcaps at $\pm1.5$~mm). The working model uses 3520 panels. $c_6/c_2$ is fitted for $|x|\le0.5r_0$.}
\label{tab:bem}
\begin{ruledtabular}
\begin{tabular}{rccccc}
Panels & $\eta$ & $c_6/c_2$ & $\kappa$ & $\kappa_z$ & $\kappa_E$\\
\hline
1920 & 1.0045 & $3.3\times10^{-3}$ & 0.8036 & $-0.01082$ & 0.02133\\
3520 & 1.0067 & $2.0\times10^{-3}$ & 0.8025 & $-0.01083$ & 0.02157\\
6200 & 1.0063 & $4.5\times10^{-4}$ & 0.8014 & $-0.01083$ & 0.02162\\
9312 & 1.0056 & $-7.8\times10^{-5}$ & 0.8007 & $-0.01080$ & 0.02158\\
13080 & 1.0050 & $-1.7\times10^{-4}$ & 0.8002 & $-0.01082$ & 0.02162\\
17952 & 1.0046 & $-1.9\times10^{-4}$ & 0.7999 & $-0.01083$ & 0.02164\\
2-D, $L\to\infty$ & 1.0035 & $-1.5\times10^{-4}$ & --- & 0 & ---\\
\end{tabular}
\end{ruledtabular}
\end{table}

\subsection{Per-ion residual maps}
Figure~\ref{M-fig:field}(b) shows the fraction of the micromotion shift left by Eq.~(\ref{M-eq:local}) for opposite unbalanced pairs, computed from the BEM fields at the $^{88}$Sr$^+$ magic ratio. It is zero on the axis and about 1\% elsewhere (median 1.1\%, and 0.5\% at $x=2~\mu$m, $z=200~\mu$m). For the same-pair and balanced wirings the residual is zero to machine precision ($<10^{-28}$) over the whole region, as Proposition~\ref{M-prop:geom} requires. Figure~\ref{M-fig:field}(c) gives absolute values for an ion 1~$\mu$m off axis, typical of an uncompensated stray field. At $z=200~\mu$m the shift is $1.4\times10^{-15}$ for single-tone drive at 20~MHz, $5.1\times10^{-16}$ for mixed wiring, $2.6\times10^{-18}$ for opposite pairs, and zero for same-pair or balanced wiring. Axial micromotion along a linear crystal, which dominates in unbalanced traps with nearby endcaps ($\kappa_z\ne0$), is therefore cancelled at first order by the two-tone magic condition, in the same way as by single-tone drive at $\Omega_m$, provided the wiring satisfies Proposition~\ref{M-prop:geom}.

\subsection{Three-dimensional trajectories in the computed field}
To test the theory without the pseudopotential or first-order approximations, we fitted the BEM basis potentials in a $120\times120\times300~\mu$m$^3$ box by polynomials of total degree 6 (relative field error $1.2\times10^{-8}$). We then integrated the full three-dimensional equations of motion,
\begin{equation}
\ddot{\mathbf r}=\frac{Q}{m}\Big[\sum_iV_i\cos(\Omega_it+\varphi_i)\,\mathbf e_i(\mathbf r)-U_E\nabla\Phi_E(\mathbf r)+\mathbf E_s\Big],
\label{eq:eom3d}
\end{equation}
with both tones, the dc endcap potential ($\omega_z/2\pi=0.3$~MHz, $U_E=37.5$~V) and a stray field of 5~V/m radially plus an axial bias that holds the ion at $z\approx50~\mu$m. The shift follows exactly from Eq.~(\ref{M-eq:identity}) using the time-averaged $\langle v^2\rangle$ and $\langle a^2\rangle$ of the electric acceleration. The results are given in Table~\ref{M-tab:traj} of the main text.

\emph{Numerical details.} Rod surfaces are divided into curved quadrilateral panels (24 in angle; axially graded from 0.08~mm at the center to 0.6~mm at the ends), and rod ends and endcaps into annular-sector panels. Matrix entries use a one-point rule for distances $d>4h_j$ ($h_j$ the panel diameter), $4\times4$ Gauss--Legendre quadrature for $1.5h_j<d\le4h_j$, $8\times8$ quadrature for $d\le1.5h_j$, and Eq.~(\ref{eq:self}) on the diagonal. Six right-hand sides give the basis potentials. Fields at evaluation points use $4\times4$ quadrature on every panel. The two-dimensional reference solves the logarithmic-kernel problem for infinite rods with a zero-net-charge constraint and an unknown additive constant. For the trajectories, the basis potentials were fitted in the box $|x|,|y|\le60~\mu$m, $|z|\le150~\mu$m by polynomials of total degree $\le6$ (84 terms) using 2500 random points; the relative RMS fit error is $1.6\times10^{-8}$ for the rod potentials and $3\times10^{-7}$ for the endcaps, and the median relative field error at 40 test points is $1.2\times10^{-8}$. Equation~(\ref{eq:eom3d}) was integrated by fixed-step fourth-order Runge--Kutta (200 steps per period of $\Omega_0$) with damping $0.02\,\omega_z$ for 900 periods, and averages were taken over the last 150 periods.

\section{Drive electronics}
\label{sec:elec}
\subsection{Amplitude noise and parametric heating}
\label{sec:heat}
After EMM is cancelled, the leading motional shift in many ion clocks is time dilation from secular motion, which grows with the heating rate. We derive the parametric heating rate from fluctuations of the two tones and state the conventions explicitly.

\emph{Stiffness fluctuations.} In the pseudopotential approximation the radial stiffness is $\omega^2=K_0+\sum_iK_i$ with $K_i=q_i^2\Omega_i^2/8\propto V_i^2/\Omega_i^2$, and $w_i=K_i/\omega^2$. Let the amplitude of tone $i$ be $V_i[1+\alpha_i(t)]$ and its instantaneous frequency $\Omega_i[1+y_i(t)]$, where $\alpha_i=\delta V_i/V_i$ is the fractional amplitude (voltage) fluctuation and $y_i$ the fractional frequency fluctuation. If $S_{V,i}(f)$ is the one-sided spectral density of $\delta V_i$ in V$^2$/Hz, then $S_{\alpha,i}=S_{V,i}/V_i^2$. For Fourier frequencies $f\ll\Omega_i/2\pi$ the pseudopotential follows these fluctuations adiabatically, and to first order
\begin{equation}
\epsilon(t)\equiv\frac{\delta(\omega^2)}{\omega^2}=\sum_iw_i\big[2\alpha_i(t)-2y_i(t)\big].
\label{eq:eps}
\end{equation}
\emph{Heating rate.} For $\ddot x+\omega^2[1+\epsilon(t)]x=0$ with stationary $\epsilon$, first-order perturbation theory gives exponential growth of the mean energy, $\dot{\langle E\rangle}=\Gamma\langle E\rangle$, with~\cite{Savard1997}
\begin{equation}
\Gamma=\pi^2\nu^2S_\epsilon(2\nu),\qquad \nu=\omega/2\pi,
\label{eq:gamma}
\end{equation}
where $S_\epsilon(f)$ is the \emph{one-sided} power spectral density of $\epsilon$, in Hz$^{-1}$, defined by $\langle\epsilon^2\rangle=\int_0^\infty S_\epsilon(f)\,df$, and $f$ and $\nu$ are ordinary frequencies. Only the component of the noise at twice the secular frequency contributes.

\emph{Two tones.} If the fluctuations of the two tones, and the amplitude and frequency fluctuations of each tone, are mutually uncorrelated, the cross spectra vanish and $S_\epsilon=4\sum_iw_i^2[S_{\alpha,i}+S_{y,i}]$, with $S_{\alpha,i}$ and $S_{y,i}$ the one-sided spectra of $\alpha_i$ and $y_i$. Hence
\begin{equation}
\Gamma=4\pi^2\nu^2\sum_iw_i^2\big[S_{\alpha,i}(2\nu)+S_{y,i}(2\nu)\big].
\label{eq:heat}
\end{equation}
For a single tone ($w_1=1$) this reduces to $\Gamma=4\pi^2\nu^2[S_\alpha(2\nu)+S_y(2\nu)]$. If the two tones share an amplifier or modulator, their amplitude fluctuations are correlated; for fully correlated, equal fractional fluctuations the factor $\sum_iw_i^2$ becomes $(\sum_iw_i)^2=1$ and the two-tone drive gives no reduction.

\emph{Conventions and magnitudes.} Amplitude-modulation noise specified as a single-sideband level $\mathcal L_{\rm AM}(f)$ in dBc/Hz corresponds to $S_\alpha(f)=2\times10^{\mathcal L_{\rm AM}/10}$~\cite{Rubiola2008}. The frequency-noise spectrum is related to the phase-noise spectrum by $S_y(f)=(2\pi f/\Omega_i)^2S_\varphi(f)$; at $f=2\nu=2$~MHz and $\Omega_i/2\pi=8$--20~MHz the factor is 0.01--0.06, so for a quartz-derived source with phase noise no larger than its AM noise the frequency term is negligible. Phase noise enters only through this term: a constant phase offset does not change the pseudopotential. For a single tone with $\mathcal L_{\rm AM}=-150$~dBc/Hz at a 2~MHz offset, Eq.~(\ref{eq:heat}) gives $\Gamma=4\pi^2(10^6)^2\times2\times10^{-15}\approx0.08$~s$^{-1}$ at $\nu=1$~MHz. \emph{Numerical check.} To verify the prefactor and the spectral convention independently, we integrated $\ddot x+\omega^2[1+\epsilon(t)]x=0$ for $2\times10^4$ oscillators over 300 secular periods, with $\epsilon=\sum_i2w_i\alpha_i$ and $\alpha_i$ white Gaussian noise of prescribed one-sided density, and fitted the growth rate of the ensemble-averaged energy. The ratio of simulated to predicted $\Gamma$ is 0.99 for a single tone, 0.99 for the 20 + 8~MHz design with equal uncorrelated noise, 0.98 with fully correlated noise, and 0.99 with the slow-tone noise 10~dB higher; the simulated ratio $\Gamma/\Gamma_1$ for equal noise is 0.508, against $w_1^2+w_2^2=0.511$. The deviations are within the statistical scatter of the fits (about 2\%). A two-sided convention would have given a factor of 2 discrepancy.

Equation~(\ref{eq:heat}) neglects the direct (non-parametric) heating by electric-field noise near $\omega$, which is the same for single- and two-tone drive for an ion at the rf null, and higher orders in $q_i$.

\begin{figure}[tbp]
\includegraphics[width=\columnwidth]{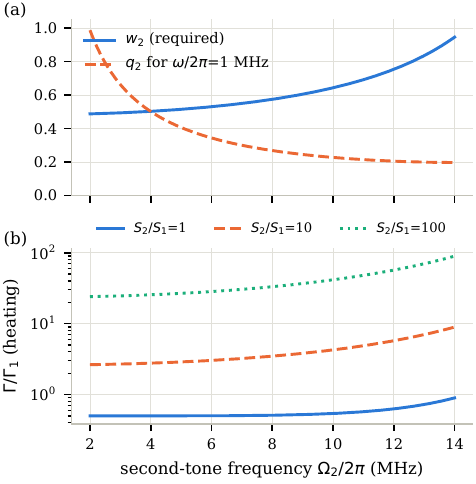}
\caption{Design trade-off for $^{88}$Sr$^+$ with $\Omega_1/2\pi=20$~MHz, as a function of the slow-tone frequency. (a) Stiffness fraction required by Eq.~(\ref{M-eq:ratio}) and the resulting $q_2$ for $\omega/2\pi=1$~MHz. (b) Parametric heating rate, Eq.~(\ref{eq:heat}), relative to single-tone drive at $\Omega_1$, for slow-tone amplitude noise equal to, 10 times, and 100 times that of the fast tone.}
\label{fig:tradeoff}
\end{figure}

The heating rate is set by the \emph{squares} of the stiffness fractions, so splitting the stiffness between two independent tones reduces heating if their noise levels are comparable: with equal, uncorrelated fractional noise, the 20 + 8~MHz $^{88}$Sr$^+$ design ($w_1=0.426$, $w_2=0.574$) has $\Gamma/\Gamma_1=w_1^2+w_2^2=0.181+0.329=0.51$, where $\Gamma_1$ is the heating rate with all stiffness in tone 1 and the same noise spectrum. The slow tone, however, is usually not filtered by a high-$Q$ helical resonator, which suppresses amplitude noise outside its ${\sim}\Omega_1/Q$ bandwidth~\cite{Siverns2012}. If its noise power is 10 or 20~dB higher, $\Gamma/\Gamma_1=w_1^2+10w_2^2=3.5$ or $w_1^2+100w_2^2=33$. Figure~\ref{fig:tradeoff} shows how this trade-off depends on $\Omega_2$ for a fixed fast tone. The quietest design keeps $\Omega_2$ low, so that a small $w_2$ suffices, but $q_2$ then grows toward the stability limit; for $\Omega_1/2\pi=20$~MHz, $\Omega_2/2\pi\approx6$--10~MHz is a good compromise. In practice the slow-tone path should include its own filtering network (Fig.~\ref{M-fig:block}); Sec.~\ref{sec:feed} shows that a dual-resonant tank provides it.

\subsection{A feed network for both tones}
\label{sec:feed}
Proposition~\ref{M-prop:geom} requires both tones on the same electrodes, so one network must deliver two high voltages to one capacitive load. A standard solution is a dual-resonant tank. The trap capacitance $C_T$ is shunted by an inductor $L_a$ and by a series branch $L_b$--$C_b$. The tank then has parallel resonances on either side of the branch's series resonance, where its impedance is high, and these can be placed at $\Omega_1$ and $\Omega_2$. Each amplifier is coupled in at its own resonance through a band-pass section that blocks the other tone.

\begin{figure}[tbp]
\includegraphics[width=0.62\columnwidth]{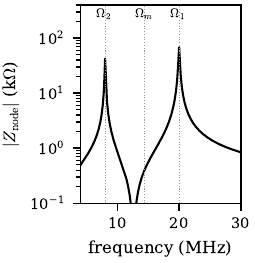}
\caption{Impedance at the trap node of the dual-resonant feed of Sec.~\ref{sec:feed} with both ports matched: resonances at $\Omega_2$ and $\Omega_1$, and a zero between them.}
\label{fig:feed}
\end{figure}

For $C_T=10$~pF, inductor quality factor 200 and series resonance at 12.6~MHz, the conditions for resonances at exactly 20 and 8~MHz give $L_a=15.7~\mu$H, $L_b=17.6~\mu$H and $C_b=9.07$~pF. With each port critically coupled, Fig.~\ref{fig:feed} shows the following:
\begin{itemize}
\item loaded quality factors of 121 and 77;
\item 0.10~W and 0.035~W for the design voltages of 166~V and 77~V;
\item 26--34~dB isolation per band-pass section between the ports;
\item noise 1~MHz from either tone suppressed by 21--26~dB relative to the carrier.
\end{itemize}
The slow tone is therefore filtered as well as the fast one, which removes the 10--20~dB noise penalty assumed for an unfiltered slow tone in Fig.~\ref{fig:tradeoff}. Both rods of a pair are fed from the same tank node, so the rod-to-rod matching of Sec.~\ref{sec:match} applies to both tones alike. This lumped design is illustrative: helical resonators reach higher $Q$, and the same topology can be realized with a helical resonator for the main tone and a lumped branch for the second.

\section{Numerical methods}
\label{sec:num}
\emph{Harmonic balance.} The linear system, Eq.~(\ref{M-eq:hb}), has dimension $2M+1$. Uniform forcing terms $g\sin(N\Omega_0t+\psi)$, used for quadrature micromotion, add $\pm ge^{\pm i\psi}/2i$ to the right-hand side at $n=\pm N$, and a dc confinement $k_0$ enters the diagonal. Table~\ref{tab:hbconv} shows convergence in $M$.

\begin{table}[h]
\caption{Harmonic-balance convergence: residual EMM shift at the lowest-order magic condition ($^{88}$Sr$^+$, 20 + 8~MHz, $\omega/2\pi=1$~MHz, $E_s=1$~V/m).}
\label{tab:hbconv}
\begin{ruledtabular}
\begin{tabular}{cc}
$M$ & $\Delta\nu/\nu_0$\\
\hline
40 & $-1.21464115\times10^{-21}$\\
80 & $-1.21464115\times10^{-21}$\\
120 & $-1.21464115\times10^{-21}$\\
\end{tabular}
\end{ruledtabular}
\end{table}

\emph{Floquet stability and Lyapunov exponents.} The monodromy matrix over $T=2\pi/\Omega_0$ was computed by classical fourth-order Runge--Kutta integration of the two fundamental solutions, with 320 steps per period of the fast tone, simultaneously for a $240\times240$ grid of $(q_1,q_2)$. For arbitrary ratios we integrated for 500 periods of $\Omega_1$ with 40 steps per period, renormalized the state every period, and report the mean logarithmic growth rate.

\emph{Time-domain validation.} Equation~(\ref{M-eq:eom}) was integrated with an eighth-order Dormand--Prince method (relative tolerance $10^{-10}$), with damping $\gamma=0.01\,\omega$ added to remove transients; averages were taken over the last 200 periods of $\Omega_0$.

\emph{Exact Mathieu exponents.} Single-tone secular frequencies used in Eq.~(\ref{M-eq:Oeffsec}) and Fig.~\ref{M-fig:exact} were obtained from $\cos\pi\beta=\tfrac12\mathrm{tr}\,\mathsf M$ for the equation $\ddot x+2q\cos(2\tau)x=0$ integrated over $\tau\in[0,\pi]$ with 4000 Runge--Kutta steps, and $\omega_i=\beta_i\Omega_i/2$.

\emph{Exact magic point and phase scans.} The exact magic fraction is the root in $w_2\in[0.02,0.98]$ of the harmonic-balance shift at fixed total rf stiffness, found by Brent's method to tolerance $10^{-12}$. The amplitude of the phase dependence for ratio $N_1{:}N_2$ is the $\cos(N_1\varphi)$ Fourier component of 16 equally spaced phases in $[0,2\pi)$.

\emph{Monte Carlo of the $\Delta\alpha_0$ campaign.} The shift as a function of $w_2$ was tabulated by harmonic balance on 241 points and interpolated by cubic splines; each trial draws the calibration error of $w_2$, the cross-talk, the state offset and independent clock noise for seven points, fits a weighted straight line and inverts with Eq.~(\ref{M-eq:Ominv}); 4000 trials per scenario (1500 for each budget line). The single-tone frequency sweep used for comparison tabulates the shift of a single tone by harmonic balance on 161 points within $\pm2\%$ of $\Omega_m$, with the rf amplitude set to hold $\omega/2\pi=1$~MHz; each trial draws an independent $10^{-5}$ error on $\omega^2$ at each of seven frequencies (acting through the $\mathcal O(q^2)$ residual), the same state offset and clock noise, and fits a straight line in $\Omega$.

\emph{$^{226}$Ra$^+$ design.} The exact magic share for each value of $\Delta\alpha_0$ was found by Brent's method on the harmonic-balance shift (truncation $M=80$), with $\nu_0=c/728.2$~nm and mass 226.0254~u.

\emph{What the numerical checks do and do not show.} The checks above establish numerical accuracy: harmonic-balance truncation (Table~\ref{tab:hbconv}), agreement with time-domain integration, root-finding tolerances, grid and integration-step convergence of the stability maps, and boundary-element mesh convergence (Table~\ref{tab:bem}). They do not test the physical model, whose assumptions are: the pseudopotential or exact single-particle equations of motion with the stated fields; electrode fields from the idealized geometry of Sec.~\ref{sec:bemfull}, without patch potentials or machining errors; the wiring and phases specified for each calculation; and, for the Monte Carlo simulation, the noise and calibration model of Sec.~\ref{M-sec:dalpha}.

\bibliography{refs}